\documentclass[11pt,letterpaper]{article}

\usepackage[utf8]{inputenc}
\usepackage[T1]{fontenc}
\usepackage{lmodern}
\usepackage[margin=1in]{geometry}
\usepackage{microtype}
\usepackage{amsmath,amssymb,amsthm,mathtools}
\usepackage{enumitem}
\usepackage{xcolor}
\usepackage[
  colorlinks=true,
  linkcolor=blue!60!black,
  citecolor=green!45!black,
  urlcolor=blue!60!black,
  pdftitle={More Bang for Your Buck: Advanced Cryptography from Subexponential Hardness of an NP-Complete Problem},
  pdfauthor={Jonathan Katz},
  pdfsubject={Cryptography and Security},
  bookmarksnumbered=true
]{hyperref}

\theoremstyle{plain}
\newtheorem{theorem}{Theorem}[section]
\newtheorem{lemma}[theorem]{Lemma}
\newtheorem{proposition}[theorem]{Proposition}
\newtheorem{corollary}[theorem]{Corollary}

\theoremstyle{definition}
\newtheorem{definition}[theorem]{Definition}
\newtheorem{construction}[theorem]{Construction}

\theoremstyle{remark}
\newtheorem{remark}[theorem]{Remark}

\numberwithin{equation}{section}

\renewcommand{\eqref}[1]{Equation~(\ref{#1})}

\newcommand{\ZZ}{\mathbb{Z}}
\newcommand{\QQ}{\mathbb{Q}}
\newcommand{\RR}{\mathbb{R}}
\newcommand{\FF}{\mathbb{F}}
\newcommand{\EE}{\mathbb{E}}

\newcommand{\bA}{\mathbf{A}}
\newcommand{\bB}{\mathbf{B}}
\newcommand{\bC}{\mathbf{C}}
\newcommand{\bE}{\mathbf{E}}
\newcommand{\bF}{\mathbf{F}}
\newcommand{\bG}{\mathbf{G}}
\newcommand{\bH}{\mathbf{H}}
\newcommand{\bI}{\mathbf{I}}
\newcommand{\bK}{\mathbf{K}}
\newcommand{\bR}{\mathbf{R}}
\newcommand{\bS}{\mathbf{S}}
\newcommand{\bV}{\mathbf{V}}
\newcommand{\bW}{\mathbf{W}}
\newcommand{\bX}{\mathbf{X}}

\newcommand{\ba}{\mathbf{a}}
\newcommand{\bb}{\mathbf{b}}
\newcommand{\bc}{\mathbf{c}}
\newcommand{\be}{\mathbf{e}}
\newcommand{\bp}{\mathbf{p}}
\newcommand{\br}{\mathbf{r}}
\newcommand{\bs}{\mathbf{s}}
\newcommand{\bt}{\mathbf{t}}
\newcommand{\bu}{\mathbf{u}}
\newcommand{\bv}{\mathbf{v}}
\newcommand{\bw}{\mathbf{w}}
\newcommand{\bx}{\mathbf{x}}
\newcommand{\by}{\mathbf{y}}
\newcommand{\bz}{\mathbf{z}}
\newcommand{\bzero}{\mathbf{0}}

\newcommand{\cA}{\mathcal{A}}
\newcommand{\cB}{\mathcal{B}}
\newcommand{\cC}{\mathcal{C}}
\newcommand{\cD}{\mathcal{D}}
\newcommand{\cF}{\mathcal{F}}
\newcommand{\cH}{\mathcal{H}}
\newcommand{\cL}{\mathcal{L}}
\newcommand{\cS}{\mathcal{S}}
\newcommand{\cT}{\mathcal{T}}
\newcommand{\cX}{\mathcal{X}}

\newcommand{\GapSVP}{\mathrm{GapSVP}}
\newcommand{\HS}{\mathrm{HS}}
\newcommand{\LWE}{\mathrm{LWE}}
\newcommand{\NP}{\mathrm{NP}}
\newcommand{\TV}{\mathsf{SD}}
\newcommand{\Adv}{\mathrm{Adv}}
\newcommand{\poly}{\operatorname{poly}}
\newcommand{\im}{\operatorname{im}}
\newcommand{\rk}{\operatorname{rk}}
\newcommand{\dist}{\operatorname{dist}}
\newcommand{\sgn}{\operatorname{sgn}}
\newcommand{\bitlen}{\operatorname{bitlen}}

\newcommand{\rnd}{\mathrm{rnd}}
\newcommand{\KeyGen}{\mathrm{KeyGen}}
\newcommand{\Enc}{\mathrm{Enc}}
\newcommand{\Dec}{\mathrm{Dec}}
\newcommand{\SigGen}{\mathrm{SigGen}}
\newcommand{\Sign}{\mathrm{Sign}}
\newcommand{\Ver}{\mathrm{Ver}}
\newcommand{\Sim}{\mathrm{Sim}}
\newcommand{\MS}{\mathrm{MS}}
\newcommand{\pk}{\mathrm{pk}}
\newcommand{\sk}{\mathrm{sk}}
\newcommand{\vk}{\mathrm{vk}}
\newcommand{\ct}{\mathrm{ct}}
\newcommand{\cm}{\mathrm{cm}}
\newcommand{\msg}{\mathrm{msg}}
\newcommand{\precL}{L_{\mathrm{prec}}}
\newcommand{\mulen}{\mu_{\mathrm{len}}}
\newcommand{\getsr}{\leftarrow}
\newcommand{\nint}[1]{\lfloor #1 \rceil}

\title{\bf More Bang for Your Buck:\\ Advanced Cryptography from Subexponential Hardness of an NP-Complete Problem}
\author{Jonathan Katz\thanks{Google}}
\date{December 28, 2026}

\begin{document}
\maketitle

\begin{abstract}
Hair and Sahai recently constructed a (CPA-secure) public-key encryption scheme from the assumed subexponential worst-case hardness of an $\NP$-complete promise problem. We show that the same assumption implies substantially more:
\begin{itemize}[nosep]
  \item oblivious transfer;
  \item CCA-secure public-key encryption;
  \item compact leveled fully homomorphic encryption;
  \item identity-based encryption; and
  \item non-interactive zero-knowledge proofs for $\NP$.
\end{itemize}
A key technical tool for the last three results is an extension of the work of Hair and Sahai showing that their assumption implies the hardness of unbounded-sample, polynomial-modulus decision $\LWE$ with any fixed polynomial modulus-to-noise ratio.

\bigskip\noindent
{\bf Note:} \emph{The results of this paper were found using internal Gemini models. While the results are believed to be correct, they have not been rigorously verified.}
\end{abstract}

\section{Introduction}\label{sec:intro}

In a recent manuscript, Hair and Sahai~\cite{HS26pke} showed that subexponential worst-case hardness of a specific $\NP$-complete promise problem implies CPA-secure public-key encryption (PKE). Specifically, they show that for any $\varepsilon, \delta > 0$ with $\varepsilon + \delta < 1/2$, worst-case hardness of $n^{1/2-\varepsilon}$-$\GapSVP$---which is $\NP$-complete under deterministic, polynomial-time Karp reductions~\cite{HS26np}---against randomized algorithms running in time $2^{n^{1-\delta}}\poly(b)$ (where $n$ is the lattice rank and $b$ is the input length) implies the existence of PKE.

It is natural to ask how much further this result can be pushed. Although Hair and Sahai prove hardness of a decision learning-with-errors ($\LWE$) problem based on their assumption~\cite[Equation~(3.1)]{HS26pke}, they do so for a single parameter setting indexed by the $\LWE$ secret dimension~$M$ (subexponential in the worst-case $\GapSVP$ rank $n$): namely, an exponential modulus $q = 2^{32M}$, a fixed quadratic sample count $m = \Theta(M^2)$, and a fixed noise rate $\sigma = M^{-3}$. Standard $\LWE$-based constructions from the literature therefore do not automatically apply.

We show that the Hair--Sahai assumption nevertheless implies several stronger primitives. Based directly on their results, we show how to obtain a two-message oblivious transfer (OT) protocol and CCA-secure PKE. Neither is known to follow generically from CPA-secure PKE, and in fact (partial) black-box separation results are known~\cite{GKMRV00,GMM07}. Our OT protocol uses the classical two-key paradigm~\cite{EGL85} along with the fact---already shown in~\cite{HS26pke}---that public keys of the Hair--Sahai scheme are pseudorandom; known compilers can then be used to upgrade its security~\cite{GMW87,Hai08,HIKLP11,CLOS02,CR03}. Our construction of a CCA-secure PKE scheme proceeds by constructing a lossy trapdoor function (LTDF) following~\cite{PW11}, and then applying the Mol--Yilek result~\cite{MY10} (building on~\cite{RS09}).

We next show that the Hair--Sahai assumption implies the hardness of unbounded-sample decision $\LWE$ with a polynomial modulus and any fixed polynomial modulus-to-noise ratio, along with prime-modulus, discrete-Gaussian, and normal-form~\cite{ACPS09} variants. We do this by relaxing the parameter bounds inside their reduction and then applying a dimension-expansion and modulus-switching reduction in the style of Brakerski et al.~\cite{BLPRS13}. We then show, using existing results from the literature, that this can be used to obtain compact leveled fully homomorphic encryption (FHE)~\cite{GSW13,BV14,AP14}, adaptively secure anonymous identity-based encryption (IBE)~\cite{CHKP10,MP12,GPV08,BR09}, and non-interactive zero-knowledge (NIZK) proofs for $\NP$~\cite{PS19,CCHLRRW19,FLS99,ACPS09}. 

\section{Preliminaries}\label{sec:prelim}

\subsection{Notation and Basic Facts}\label{sec:prelim-notation}

Following~\cite{HS26pke}, we write vectors and matrices in boldface, use row vectors by default (identifying $\ZZ_q^{m \times 1}$ with $\ZZ_q^m$ where convenient), set $[k] := \{1, \dots, k\}$, and write $\log$ for $\log_2$ and $\ln$ for the natural logarithm. We write $\mathbf{1}[E]$ for the indicator of $E$, $x \getsr S$ for a uniform draw from a finite set $S$, $U(S)$ for the uniform distribution on $S$, and $\nint{x} := \lfloor x + 1/2 \rfloor$ (applied coordinatewise to vectors). 

\medskip\noindent{\bf Modular rounding.}
Identify $\ZZ_q$ with $\{0, \dots, q-1\}$, and let $\lvert y \rvert_q := \min_{k \in \ZZ} \lvert y - kq \rvert \in [0, q/2]$. Whenever $p, q \ge 1$ satisfy $2p \mid q$, set $s_p := q/p$ (even) and define $\rnd_p : \ZZ_q \to \{0, \dots, p-1\}$ (applied coordinatewise to vectors) by $\rnd_p(y) := \lfloor (Y + s_p/2)/s_p \rfloor \bmod p$ for any integer lift $Y \equiv y \pmod q$; shifting $Y$ by $kq = k p s_p$ shifts the floor by $kp$, so $\rnd_p$ is well-defined.

\begin{lemma}\label{lem:rounding}
Let $\ell \ge 1$, $p := 2^{\ell+1}$, and $2p \mid q$; put $s_p := q/p$.
\begin{enumerate}[nosep,label=(\roman*)]
  \item For every $Y \in \ZZ$, $s_p\,\rnd_p(Y \bmod q) \equiv Y + \eta \pmod q$ for some integer $\eta \in (-s_p/2, s_p/2]$.
  \item For every $Y_0 \in \ZZ$, $\bigl\lvert \{\rnd_p((Y_0 + e) \bmod q) : e \in \ZZ,\; \lvert e \rvert < s_p/2\} \bigr\rvert \le 2$.
  \item For all $Y_0, w, e \in \ZZ$ with $\lvert e \rvert < s_p/2$, setting $z := \rnd_p((Y_0 + \frac{q}{2^\ell} w + e) \bmod q)$ yields $\rnd_{2^\ell}((s_p z - Y_0) \bmod q) = w \bmod 2^\ell$.
\end{enumerate}
\end{lemma}
\begin{proof}
For~(i), put $a := \lfloor (Y + s_p/2)/s_p \rfloor$; then $\eta := a s_p - Y \in (-s_p/2, s_p/2]$ satisfies $s_p\,\rnd_p(Y \bmod q) \equiv a s_p \pmod q$. For~(ii), the values $u(e) := (Y_0 + e + s_p/2)/s_p$ for $\lvert e \rvert < s_p/2$ have diameter strictly less than $1$, so $\lfloor u(e) \rfloor$ lies in $\{\lfloor u_{\min} \rfloor, \lfloor u_{\min} \rfloor + 1\}$. For~(iii), by~(i) we have $s_p z - Y_0 \equiv \frac{q}{2^\ell} w + e + \eta \pmod q$ with $\lvert e + \eta \rvert < s_p = q/2^{\ell+1}$, so $((q/2^\ell) w + e + \eta + q/2^{\ell+1})/(q/2^\ell) \in (w, w+1)$ has floor~$w$.
\end{proof}

\paragraph{Statistical distance and leftover hash lemma.}
Write $\TV(P, Q) := \sup_E \lvert P(E) - Q(E) \rvert$ for the statistical distance between $P$ and $Q$, which cannot increase under any (possibly randomized) map. A finite family $\cH$ of functions $\cX \to \mathcal{Y}$ is \emph{universal} if $\Pr_{h \getsr \cH}[h(x) = h(x')] \le 1/\lvert \mathcal{Y} \rvert$ for all distinct $x, x' \in \cX$. By the leftover hash lemma~\cite{HILL99}, for any random variable $X$ on $\cX$ with collision probability $\mathrm{cp}(X) := \sum_{x \in \cX} \Pr[X = x]^2$ and an independent $h \getsr \cH$,
\begin{equation}\label{eq:lhl}
  \TV\bigl((h, h(X)),\, (h, U(\mathcal{Y}))\bigr) \le \frac{1}{2}\sqrt{\lvert \mathcal{Y} \rvert \cdot \mathrm{cp}(X)}.
\end{equation}
For \emph{every} integer $q \ge 2$, the family $\bx \mapsto \bx\bR \bmod q$ ($\bR \getsr \ZZ_q^{m \times k}$) is universal on $\{0,1\}^m$, since for distinct $\bx, \bx' \in \{0,1\}^m$ the vector $\bx - \bx'$ has a $\pm 1$ entry (a unit modulo $q$).

\medskip\noindent{\bf Lattices and Gaussians.}
For a lattice $\Lambda \subset \RR^d$, let $\det(\Lambda)$ be its covolume and $\lambda_1(\Lambda) := \min_{\bzero \ne \bv \in \Lambda} \|\bv\|_2$. For $r > 0$ and $\bx \in \RR^d$, put $\rho_r(\bx) := \exp(-\pi \|\bx\|_2^2 / r^2)$, and for countable $S \subset \RR^d$ put $\rho_r(S) := \sum_{\bx \in S} \rho_r(\bx)$. When $0 < \rho_r(S - \bc) < \infty$, the discrete Gaussian $D_{S, r, \bc}$ assigns probability $\rho_r(\bx - \bc)/\rho_r(S - \bc)$ to $\bx \in S$ (omitting $\bc$ when $\bc = \bzero$). Note that $\rho_{\sqrt{2\pi}\, v}(\bx - \bc) = \exp(-\|\bx - \bc\|_2^2 / (2v^2))$.

By one-dimensional Poisson summation (see~\cite{Reg09}; cf.~\cite[Theorem~3.5]{HS26pke}), for all $v > 0$, $r = \sqrt{2\pi}\, v$, and $a \in \RR$,
\begin{equation}\label{eq:poisson-1d}
  \rho_r(\ZZ - a) = r \sum_{k \in \ZZ} e^{-2\pi i k a} e^{-2\pi^2 v^2 k^2} \le r \sum_{k \in \ZZ} e^{-2\pi^2 v^2 k^2} = \rho_r(\ZZ).
\end{equation}
When $v \ge 1$, we have $2\sum_{k=1}^\infty e^{-2\pi^2 v^2 k^2} \le 2\sum_{k=1}^\infty e^{-2\pi^2 v^2 k} < 4 e^{-2\pi^2 v^2}$, and hence
\begin{equation}\label{eq:smooth-1d}
  \rho_{\sqrt{2\pi}\, v}(\ZZ - a) \in \sqrt{2\pi}\, v\,\bigl[1 - \delta(v),\, 1 + \delta(v)\bigr],
  \qquad
  \delta(v) := 4 e^{-2\pi^2 v^2} \le \tfrac{1}{4}.
\end{equation}
We also use four standard one-dimensional Gaussian bounds: (i)~$\Pr[\lvert N(0,1) \rvert \ge u] \le 2 e^{-u^2/2}$ for $u > 0$; (ii)~$\TV(N(\mu, s^2), N(0, s^2)) = \Pr[\lvert N(0,1) \rvert \le \lvert \mu \rvert/(2s)] \le \lvert \mu \rvert / s$ for $\mu \in \RR$, $s > 0$; (iii)~$\TV(N(0, s_1^2), N(0, s_2^2)) \le 2\lvert \ln(s_1/s_2) \rvert$ for $s_1, s_2 > 0$~\cite[proof of Lemma~5.1]{HS26pke}; and (iv)~for $s \ge 1$, the density of $N(0, s^2) \bmod 1$ at $x \in [0, 1)$ is $\frac{1}{\sqrt{2\pi}\, s}\rho_{\sqrt{2\pi}\, s}(\ZZ + x) \le 1 + \delta(s) < 2$ by~\eqref{eq:smooth-1d}.

\subsection{Results from Hair and Sahai}\label{sec:prelim-hs}

Following~\cite[Section~1.1]{HS26pke}, all algorithms are \emph{uniform, randomized, and classical}, and running time counts bit operations on every execution (including on inputs violating a promise). A \emph{strict-PPT} algorithm halts within a fixed polynomial in its input length on every choice of its random coins (and, for oracle algorithms, all oracle answers). Unless stated otherwise, all schemes and adversaries are uniform strict-PPT, and the unary security parameter is implicitly provided to all algorithms of a scheme.

For $\gamma : \ZZ_{\ge 1} \to [1, \infty)$, an instance of the promise problem $\gamma$-$\GapSVP$ is a positive definite rational Gram matrix of a basis of a rank-$n$ lattice $L$ together with a positive rational $s^2$; YES instances have $\lambda_1(L) \le s$ and NO instances have $\lambda_1(L) > \gamma(n) s$. For $T : \ZZ_{\ge 1} \to \RR_{\ge 1}$, $\gamma$-$\GapSVP$ is \emph{hard for time $T$} if every uniform randomized algorithm running in time $T(n)\poly(b)$ (where $b$ is the input bit length) errs with probability strictly greater than $1/3$ on some promised instance of rank~$n$, for every sufficiently large $n$.

\begin{definition}[Assumption $\HS(\kappa)$]\label{def:hs-assump}
Let $C_0 \ge 1$ be the absolute integer of~\cite[Theorem~6.6]{HS26pke} and set $C := C_0 + 4$. For a fixed rational $0 < \kappa < 1$, Assumption $\HS(\kappa)$ states that $n^{\kappa}$-$\GapSVP$ is hard for time $2^{n^{1-\kappa}(\ln n)^C}$.
\end{definition}

\begin{definition}[Decision $\LWE$]\label{def:lwe}
For integers $M, m \ge 1$, $q \ge 2$, and real $\sigma > 0$, define the following distributions over $\ZZ_q^{m \times M} \times \ZZ_q^{m}$:
\[
  \cD_{\LWE}(M, m, q, \sigma) := (\bA,\, \bA\bz^\top + \be^\top \bmod q),
  \qquad
  \cD_U(M, m, q) := (\bA,\, \bu^\top),
\]
where $\bA \getsr \ZZ_q^{m \times M}$, $\bz \getsr \ZZ_q^M$, $\bu \getsr \ZZ_q^{m}$, and the entries of $\be \in \ZZ^{m}$ are independent, with each $e_i \sim \nint{N(0, q^2\sigma^2)}$. For $m, q, \sigma$ parameterized by $M$, the advantage of an algorithm $D$ is
\[
  \Adv(D; M) := \bigl\lvert \Pr[D(1^M, \cD_{\LWE}(M, m, q, \sigma)) = 1] - \Pr[D(1^M, \cD_U(M, m, q)) = 1] \bigr\rvert;
\]
$D$ is \emph{successful} if $\Adv(D; M)$ is non-negligible in $M$. 
\end{definition}

\begin{theorem}[{\cite[Theorem~1.2 and Section~6.8]{HS26pke}}]\label{thm:hs-lwe}
Fix a rational $0 < \kappa < 1$. Under $\HS(\kappa)$, there is no successful strict-PPT distinguisher for decision $\LWE$ with parameters
\begin{equation}\label{eq:hs-params}
  q = 2^{32M}, \qquad m = (M+1)\log q + 2M = 32M^2 + 34M, \qquad \sigma = M^{-3}.
\end{equation}
\end{theorem}

\begin{remark}[Variants of the hypothesis]\label{rem:hs-variants}
Three companion hypotheses from~\cite{HS26pke} may replace $\HS(\kappa)$ in Theorem~\ref{thm:hs-lwe} and---as noted in the proof of Proposition~\ref{prop:gen-lwe}---in every result of this paper:
\begin{enumerate}[nosep,label=(\roman*)]
  \item \emph{Real exponents~\cite[Corollary~1.3]{HS26pke}:} For any real $\varepsilon, \delta > 0$ with $\varepsilon + \delta < 1/2$, hardness of $n^{1/2-\varepsilon}$-$\GapSVP$ for time $2^{n^{1-\delta}}$ implies $\HS(\kappa)$ for any rational $\kappa \in (\delta, 1/2 - \varepsilon]$.
  \item \emph{Interval hardness~\cite[Theorem~6.10 and Remark~6.11]{HS26pke}:} For any rational $\rho \ge 1$ with $\rho(1-\kappa) < 1$ and integer $a \ge 2$, it suffices that every uniform algorithm in time $2^{n^{\rho(1-\kappa)}(\ln n)^{C_0+4}}\poly(b)$ errs with probability $> 1/3$ somewhere in every rank interval $[x, a x^\rho]$ for all large $x$.
  \item \emph{Fallback without~\cite[Section~7]{HS26pke}:} By~\cite[Theorem~4.8]{HS26pke}, for any rational $\beta \in [1 - 2\kappa/5, 1)$, hardness of $n^\kappa$-$\GapSVP$ for time $2^{n^\beta (\ln n)^3}$ suffices without invoking~\cite[Theorem~6.6]{HS26pke}.
\end{enumerate}
\end{remark}

\begin{lemma}[Bounded-time samplers; cf.~{\cite[Section~3.1]{HS26pke}}]\label{lem:hs-samplers}
\leavevmode
\begin{enumerate}[nosep,label=(\alph*)]
  \item \emph{Discrete Gaussian:} Given rationals $c$ and $v^2$ ($v \ge 1$) and unary $P \ge 2$, a uniform randomized algorithm halts in worst-case time $\poly(\bitlen(c, v^2), P)$ and outputs $z \in \ZZ$ always satisfying $\lvert z - c \rvert \le 2(P+2)v + 1$, within statistical distance $e^{-\Omega(P^2)}$ of $D_{\ZZ, \sqrt{2\pi}\, v, c}$ (absolute implied constant). Moreover, $\TV(D_{\ZZ, \sqrt{2\pi}\, v, c},\, \nint{N(c, v^2)}) = O(1/v)$ uniformly in $c \in \RR$ and $v \ge 1$.
  \item \emph{Scaled and rounded normal:} Given unary $\precL \ge 2$, running~(a) at $c = 0$, $v = 2^{\precL}$, $P = \precL$ and scaling by $2^{-\precL}$ gives a dyadic rational $\hat{g}$ that couples to $Z \sim N(0, 1)$ with $\lvert \hat{g} - Z \rvert \le 2^{-\precL}$ except with probability $O(2^{-\precL})$. Hence for any rational $s_0 \ge 1$, $\nint{s_0 \hat{g}}$ is computable in worst-case time $\poly(\precL, \bitlen(s_0))$ and lies within statistical distance $O((1 + s_0) 2^{-\precL})$ of $\nint{N(0, s_0^2)}$.
  \item \emph{Capped uniform:} Given $K \ge 1$ and unary $P \ge 2$, rejection sampling from $\{0, \dots, 2^{\lceil \log K \rceil} - 1\}$ capped at $P^2$ trials (defaulting to $0$) runs in worst-case time $\poly(P, \log(K+1))$ and lies within statistical distance $2^{-P^2}$ of $U(\{0, \dots, K-1\})$. Consequently, $t \le K$ steps of Fisher--Yates shuffling sample a $t$-subset of $[K]$ (or a permutation in $S_K$ when $t = K$) in worst-case time $\poly(K, P)$ within statistical distance $t 2^{-P^2}$ of uniform.
\end{enumerate}
\end{lemma}

\noindent\emph{Sampling convention.}
To avoid repetitive bookkeeping, whenever a strict-PPT algorithm at security parameter $\lambda \in \{M, N\}$ ($\lambda \ge 2$) draws from $U(\{0, \dots, K-1\})$ (for non-power-of-two $K$), a $t$-subset of $[K]$, $S_K$ (with $K = \poly(\lambda)$), $D_{\ZZ, \sqrt{2\pi}\, v, c}$, or $\nint{N(0, s_0^2)}$ (with $v \ge 1$, $1 \le s_0 \le 2^{O(\lambda)}$, and $\poly(\lambda)$-bit rational parameters), it invokes Lemma~\ref{lem:hs-samplers} with $P = \lambda$ and $\precL = \lambda^4$. Any $\poly(\lambda)$ such draws together incur statistical distance $2^{-\Omega(\lambda^2)}$ from their ideal counterparts (and power-of-two uniform draws are exact).

\begin{lemma}[{\cite[Section~3.1 and Proposition~3.1]{HS26pke}}]\label{lem:hs-pke}
For $M \ge 2$ and $(q, m, \sigma)$ as in~\eqref{eq:hs-params}, let $(\KeyGen_{3.1}, \Enc_{3.1}, \Dec_{3.1})$ be the strict-PPT bit-encryption scheme defined as follows: $\KeyGen_{3.1}(1^M)$ draws $\bA \getsr \ZZ_q^{m \times M}$, $\bz \getsr \ZZ_q^M$, and $\be \in \ZZ^m$ with entries $\nint{N(0, q^2\sigma^2)}$ (via Lemma~\ref{lem:hs-samplers}(b), replacing entries with $\lvert e_i \rvert > q/(8m)$ by $0$), outputting $\pk := (\bA, \bA\bz^\top + \be^\top \bmod q) \in \ZZ_q^{m \times (M+1)}$ and $\sk := \bz$; $\Enc_{3.1}((\bA, \bb_0^\top), \mu)$ draws $\bv \getsr \{0,1\}^m$ and outputs $(\bv\bA,\, \bv\bb_0^\top + \mu q/2) \bmod q$; and $\Dec_{3.1}(\bz, (\ba, c))$ outputs $0$ if $\lvert c - \ba\bz^\top \rvert_q < \lvert c - \ba\bz^\top - q/2 \rvert_q$ and $1$ otherwise. Then:
\begin{enumerate}[nosep,label=(\roman*)]
  \item $\Dec_{3.1}(\sk, \Enc_{3.1}(\pk, \mu)) = \mu$ on all coins for every $M \ge 2$ and $\mu \in \{0,1\}$;
  \item $\TV(\pk, \cD_{\LWE}(M, m, q, \sigma)) = 2^{-\Omega(M^2)}$; and
  \item for $\bR \getsr \ZZ_q^{m \times (M+1)}$ and $\mu \in \{0,1\}$, $\TV\bigl((\bR, \Enc_{3.1}(\bR, \mu)),\, (\bR, U(\ZZ_q^{M+1}))\bigr) \le 2^{-M-1}$.
\end{enumerate}
\end{lemma}

\subsection{Basic Building Blocks}\label{sec:blocks}

For $d_0, k_0 \ge 1$, $q = 2^{32M}$, and $\sigma > 0$, let $\cD_{\LWE}^{(d_0, k_0)}$ denote $(\bA, \bA\bS + \bE \bmod q)$ with independent $\bA \getsr \ZZ_q^{d_0 \times M}$, $\bS \getsr \ZZ_q^{M \times k_0}$, and $\bE \in \ZZ^{d_0 \times k_0}$ having i.i.d.\ $\nint{N(0, q^2\sigma^2)}$ entries, and let $\cD_U^{(d_0, k_0)} := U(\ZZ_q^{d_0 \times M} \times \ZZ_q^{d_0 \times k_0})$.

\begin{lemma}\label{lem:multi-col}
Let $m(M), d_0(M), k_0(M) \in \ZZ_{\ge 1}$ (all $\poly(M)$-bounded) and $\sigma(M) \in \QQ$ be deterministically $\poly(M)$-time computable on input $1^M$, and put $q = 2^{32M}$. For every strict-PPT $\cB$, there is a strict-PPT distinguisher $D_{\cB}$ for $(\cD_{\LWE}(M, m, q, \sigma), \cD_U(M, m, q))$ such that, for all sufficiently large $M$ satisfying $d_0(M) \le m(M)$ and $\sigma(M) \in [1/q, 1]$,
\[
  \bigl\lvert \Pr[\cB(1^M, \cD_{\LWE}^{(d_0, k_0)}) = 1]
    - \Pr[\cB(1^M, \cD_U^{(d_0, k_0)}) = 1] \bigr\rvert
  \le k_0 \cdot \Adv(D_{\cB}; M) + 2^{-\Omega(M^2)}.
\]
\end{lemma}
\begin{proof}
This is the standard hybrid over the $k_0$ columns: $D_{\cB}(1^M, \bA', \bc^\top)$ (outputting $0$ if $M < 2$, $d_0 > m$, or $\sigma \notin [1/q, 1]$) truncates to the first $d_0$ rows $(\bA, \bc_0^\top)$, draws $j^* \in \{0, \dots, k_0 - 1\}$, puts fresh $\LWE$ columns $\bA\bs_j^\top + \be_j^\top \bmod q$ in positions $1, \dots, j^*$, $\bc_0^\top$ in position $j^* + 1$, and uniform columns in the rest, and runs $\cB$. With ideal draws its signed advantage is $1/k_0$ times that of $\cB$; our sampling convention adds $2^{-\Omega(M^2)}$ (even after multiplying by $k_0 = \poly(M)$).
\end{proof}

For $M \ge 1$, a power of two $q \ge 8$, and $m > K_0 := M \log q$, set $B_0 := m - K_0$ and define the Ajtai hash~\cite{Ajt96} $H_{\bA_0} : \{0,1\}^{m} \to \{0,1\}^{K_0}$ ($\bA_0 \in \ZZ_q^{m \times M}$) by $\bs \mapsto \bs\bA_0 \bmod q$.

\begin{lemma}\label{lem:crhf}
Suppose $q(M) \ge 8$ is a power of two, $M \log q(M) < m(M) \le q(M)/8$, and $\sigma(M) > 0$. If a strict-PPT $\cC(1^M, \bA_0)$ outputs distinct $\bs, \bs' \in \{0,1\}^{m}$ with $H_{\bA_0}(\bs) = H_{\bA_0}(\bs')$ with probability $\varepsilon_{\mathrm{coll}}(M)$ over $\bA_0 \getsr \ZZ_q^{m \times M}$ and $\cC$'s coins, then there is a strict-PPT distinguisher $D_{\cC}$ for $(\cD_{\LWE}(M, m, q, \sigma), \cD_U(M, m, q))$ with
\[
  \Adv(D_{\cC}; M) \ge \varepsilon_{\mathrm{coll}}(M)\bigl(\tfrac{3}{4} - 2 e^{-1/(512 m \sigma^2)}\bigr).
\]
\end{lemma}
\begin{proof}
$D_{\cC}(1^M, \bA_0, \bc^\top)$ runs $\cC(1^M, \bA_0)$; if it finds a collision, put $\bw := \bs - \bs' \in \{-1,0,1\}^{m} \setminus \{\bzero\}$ (so $\bw\bA_0 \equiv \bzero \pmod q$) and output $1$ iff $\lvert \bw\bc^\top \rvert_q < q/8$ (else $0$). On $\cD_U$, $\bw$ has a $\pm 1$ entry, so $\bw\bc^\top \bmod q$ is uniform and $\Pr[\lvert \bw\bc^\top \rvert_q < q/8] = (q/4 - 1)/q < 1/4$. On $\cD_{\LWE}$, $\bw\bc^\top \equiv \bw\be^\top \pmod q$; writing $\be = \tilde{\be} + \boldsymbol{\delta}$ with $\tilde{\be} \sim N(\bzero, q^2\sigma^2 \bI_{m})$ and $\|\boldsymbol{\delta}\|_\infty \le 1/2$, we have $\lvert \bw\boldsymbol{\delta}^\top \rvert \le m/2 \le q/16$ and $\bw\tilde{\be}^\top \sim N(0, \|\bw\|_2^2 q^2\sigma^2)$ with $0 < \|\bw\|_2 \le \sqrt{m}$, so $\Pr[\lvert \bw\be^\top \rvert \ge q/8] \le \Pr[\lvert \bw\tilde{\be}^\top \rvert \ge q/16] \le 2 e^{-1/(512 m \sigma^2)}$.
\end{proof}

At the parameters of~\eqref{eq:hs-params} ($K_0 = 32M^2$, $B_0 = 34M$, $m\sigma^2 = O(M^{-4})$), $\{H_{\bA_0}\}$ is collision-resistant under $\HS(\kappa)$, and Merkle--Damg\aa rd strengthening~\cite{Dam89,Mer89} extends it to a collision-resistant hash $h_{\bA_0} : \{0,1\}^{< 2^{B_0}} \to \{0,1\}^{K_0}$. It is a standard fact that $f_M(\bA_0, \bs) := (\bA_0, H_{\bA_0}(\bs))$ is one-way.
By~\cite{HILL99} (whose reduction is uniform), this yields a strict-PPT length-tripling PRG $G : \{0,1\}^k \to \{0,1\}^{3k}$ with $k = k(M) = \poly(M) \ge M$.

\section{Oblivious Transfer}\label{sec:ot}

\subsection{Two-Message Semi-Honest OT}\label{sec:ot-sh}

Any CPA-secure PKE scheme with pseudorandom public keys yields two-message semi-honest 1-out-of-2 OT~\cite{EGL85}: the receiver generates $(\pk_c, \sk_c)$ honestly and draws $\pk_{1-c}$ uniformly, and the sender encrypts $\mu_\beta$ under $\pk_\beta$. For the Hair--Sahai scheme (Lemma~\ref{lem:hs-pke}), public keys are computationally indistinguishable from uniform in $\ZZ_q^{m \times (M+1)}$ (i.e., from uniform bit strings of length $L_{\pk} := 32M m(M+1)$, since $q = 2^{32M}$) by Theorem~\ref{thm:hs-lwe} and Lemma~\ref{lem:hs-pke}(ii). Moreover, Lemma~\ref{lem:hs-pke}(iii) makes security against a semi-honest receiver \emph{statistical}.

\begin{construction}[Two-message semi-honest OT]\label{con:ot-sh}
For $M \ge 2$:
\begin{enumerate}[nosep,label=\arabic*.]
  \item $R(1^M, c)$: Run $(\pk_c, \sk_c) \leftarrow \KeyGen_{3.1}(1^M)$, draw $\pk_{1-c} \getsr \ZZ_q^{m \times (M+1)}$, and send $(\pk_0, \pk_1)$.
  \item $S(1^M, \mu_0, \mu_1)$: Send $(\ct_0, \ct_1)$, where $\ct_\beta \leftarrow \Enc_{3.1}(\pk_\beta, \mu_\beta)$ with independent coins.
  \item $R$ outputs $\Dec_{3.1}(\sk_c, \ct_c)$.
\end{enumerate}
\end{construction}

\begin{theorem}\label{thm:ot-sh}
Construction~\ref{con:ot-sh} is a two-message, strict-PPT, perfectly correct 1-out-of-2 bit OT protocol (for $M \ge 2$) with statistical security against a semi-honest receiver. For every fixed rational $0 < \kappa < 1$, under $\HS(\kappa)$ it is computationally secure against a semi-honest sender (and hides $c$ from any malicious strict-PPT sender).
\end{theorem}
\begin{proof}
Perfect correctness holds by Lemma~\ref{lem:hs-pke}(i). Given $(1^M, c, \mu_c)$, simulating $R$'s view by drawing $(\pk_c, \sk_c)$ and $\pk_{1-c}$ honestly, $\ct_c \leftarrow \Enc_{3.1}(\pk_c, \mu_c)$, and $\ct_{1-c} \getsr \ZZ_q^{M+1}$ matches the real view within statistical distance $2^{-M-1}$ by Lemma~\ref{lem:hs-pke}(iii). Given $(1^M, \mu_0, \mu_1)$, simulating $S$'s view with fresh sender coins and two independent uniform matrices $(\pk_0, \pk_1)$ is indistinguishable from the real view by Lemma~\ref{lem:hs-pke}(ii) and Theorem~\ref{thm:hs-lwe}. Since $R$ speaks first, the same indistinguishability hides $c$ from any malicious strict-PPT sender.
\end{proof}

\subsection{Upgrading Security}\label{sec:ot-mal}

Using the PRG $G : \{0,1\}^k \to \{0,1\}^{3k}$ and hash $h_{\bA_0}$ of Section~\ref{sec:blocks}, standard compilers upgrade Construction~\ref{con:ot-sh} to malicious security (against uniform strict-PPT adversaries/environments without auxiliary input). We briefly summarize three resulting variants.

\medskip\noindent{\bf Standalone malicious OT.}
Either the GMW compiler~\cite{GMW87} or the black-box compilers of Haitner et al.~\cite{Hai08,HIKLP11} give actively secure OT. Specialized to Construction~\ref{con:ot-sh}, a four-step GMW variant preserves perfect correctness: (1)~$R$ commits to $(c, r_1)$ ($r_1 \getsr \{0,1\}^{L_{\pk}}$) via Naor's two-message commitment~\cite{Nao91} from $G$; (2)~$S$ sends $r_2 \getsr \{0,1\}^{L_{\pk}}$; (3)~$R$ runs $(\pk_c, \sk_c) \leftarrow \KeyGen_{3.1}(1^M)$, sets $\pk_{1-c} := r_1 \oplus r_2$, sends $(\pk_0, \pk_1)$, and gives a zero-knowledge proof of knowledge (ZKPoK)---e.g., $M$-fold sequential Blum Hamiltonicity~\cite{Blu86} with~\cite{Nao91} and a fresh Naor string from $S$---of $(c, r_1)$ and its opening with $\pk_{1-c} = r_1 \oplus r_2$; and (4)~$S$ sends $(\ct_0, \ct_1)$ with a ZKPoK (fresh Naor string from $R$) of $(\mu_0, \mu_1, \bv_0, \bv_1)$ witnessing both encryptions, and $R$ outputs $\Dec_{3.1}(\sk_c, \ct_c)$ if it accepts. As is standard, the simulator runs in expected polynomial time (truncated via Markov's inequality when reducing to strict-PPT assumptions). Against a malicious $R^*$, the simulator extracts $(\hat{c}, \hat{r}_1)$, queries the ideal functionality for $\mu_{\hat{c}}$, and runs step~(4) with $\mu_{\hat{c}}$ and $0$: since $(c, r_1)$ is fixed before $r_2$ except with probability $2^{-k}$ (if step~(1)'s Naor string is non-binding), Lemma~\ref{lem:hs-pke}(iii) and Markov's inequality guarantee that, whenever extraction succeeds (which fails on an accepting proof with negligible probability), $\TV(\Enc_{3.1}(\pk_{1-\hat{c}}, 0), \Enc_{3.1}(\pk_{1-\hat{c}}, 1)) \le 2^{-M/2}$ except with probability $2^{-M/2} + 2^{-k}$, even under selective abort (after temporarily simulating step~(4)'s ZKPoK). Against a malicious $S^*$, the simulator commits to $(0, 0^{L_{\pk}})$, sends uniform $(\pk_0, \pk_1)$, simulates step~(3), and extracts $(\hat{\mu}_0, \hat{\mu}_1, \hat{\bv}_0, \hat{\bv}_1)$ in step~(4); on an honest $\pk_c$, Lemma~\ref{lem:hs-pke}(i) forces $\Dec_{3.1}(\sk_c, \ct_c) = \hat{\mu}_c$, eliminating $\sk_c$ so one can simulate step~(3), switch the step~(1) commitment, and switch $\pk_c$ to uniform via Theorem~\ref{thm:hs-lwe}.

\medskip\noindent{\bf Single-session UC-OT (uniform CRS).}
The CLOS compiler~\cite{CLOS02} upgrades the semi-honest OT protocol to be universally composable for static corruptions using the commit-and-prove functionality $\cF_{\mathrm{CP}}$, which for static corruptions reduces to $\cF_{\mathrm{ZK}}$ plus a statistically binding commitment~\cite{Nao91}; $\cF_{\mathrm{ZK}}$ reduces unconditionally to ideal bit commitment $\cF_{\mathrm{COM}}$. Instead of enhanced trapdoor permutations, each single-bit $\cF_{\mathrm{COM}}$ is realized in a fresh uniform CRS block $(\pk, y) \in \ZZ_q^{m \times (M+1)} \times \{0,1\}^{3k}$ (cf.~\cite{CF01,Nao91}): to commit to $b$, draw $s_b \getsr \{0,1\}^k$ and send $(\cm, c_0, c_1)$, where $\cm$ is $G(s_b)$ if $b = 0$ and $G(s_b) \oplus y$ if $b = 1$, and $c_b, c_{1-b}$ encrypt $s_b, 0^k$ bit by bit under $\Enc_{3.1}(\pk, \cdot)$; open by revealing $(b, s_b)$ and the coins of $c_b$. To extract, switch $\pk$ to an honest key (Theorem~\ref{thm:hs-lwe}), decrypt $c_0, c_1$ to $\hat{s}_0, \hat{s}_1$, and submit $1$ if $G(\hat{s}_0) \ne \cm$ and $G(\hat{s}_1) \oplus y = \cm$ (else $0$); by Lemma~\ref{lem:hs-pke}(i), this disagrees with a valid opening only if $y = G(\hat{s}_0) \oplus G(\hat{s}_1)$ (probability $\le 2^{-k}$). To equivocate, keep $\pk$ uniform, draw $s_0, s_1 \getsr \{0,1\}^k$, set $y := G(s_0) \oplus G(s_1)$, send $\cm := G(s_0)$ with $c_0, c_1$ encrypting $s_0, s_1$, and open $b$ via $s_b$; guessing an adaptively chosen $b^* \getsr \{0,1\}$ (outputting $0$ if $b \ne b^*$, with $b := 0$ if never activated), pre-sampling and switching $c_{1-b^*}$ to encrypt $0^k$ costs $\TV \le k 2^{-M}$ by Lemma~\ref{lem:hs-pke}(iii), after which PRG security of $G(s_{1-b^*})$ makes $y$ uniform. Concatenating one block per $\cF_{\mathrm{COM}}$ call and composing via~\cite{Can01} yields single-session, statically universally composable (UC) OT in a $\poly(M)$-bit uniform CRS.

\medskip\noindent{\bf Reusable-CRS multi-session UC-OT.}
Combining~\cite{CLOS02} with joint-state UC composition~\cite{CR03}, a \emph{single} uniform CRS $(\pk_{\mathrm{cca}}, y, \rho, \bA_0)$ suffices for unboundedly many concurrent OT sessions and parties (static corruptions), by realizing multi-session bit commitment $\cF_{\mathrm{MCOM}}$ (with $\cF_{\mathrm{CP}}$ using a fresh receiver-chosen Naor string per session). Let $G_2 : \{0,1\}^k \to \{0,1\}^{2k}$ be the first $2k$ bits of $G$, and map $(1^M, y)$ (for $y \in \{0,1\}^{2k}$) by a deterministic polynomial-time Karp reduction to a directed graph $H_y$ on $v_y = \poly(M) \ge 3$ vertices (depending only on $M$) that is Hamiltonian iff $y \in \im(G_2)$. With $\rho \in \{0,1\}^{3k}$ as a Naor string, this gives a reusable equivocal bit commitment~\cite{Blu86,Nao91,CLOS02}: commit to $b = 0$ by committing to the adjacency matrix of $\pi(H_y)$ for a random $\pi \in S_{v_y}$ (opening $d_0$: $\pi$ and all $v_y^2$ seeds), and to $b = 1$ by committing to $1$ on a random directed cycle $(\pi(1), \dots, \pi(v_y))$ and $0$ elsewhere (opening $d_1$: the cycle and its $v_y$ edge seeds), padding $d_0, d_1$ to length $L_d = \poly(M)$. It is binding whenever $y \notin \im(G_2)$ and $\rho$ is binding (probability $\ge 1 - 2\cdot 2^{-k}$), and equivocal when $y = G_2(s_y)$ by committing to $\pi(H_y)$.

Let $(\KeyGen_{\mathrm{cca}}, \Enc_{\mathrm{cca}}, \Dec_{\mathrm{cca}})$ be the perfectly correct, CCA-secure PKE scheme with pseudorandom public keys for message length $K_0 + L_d$ from Corollary~\ref{cor:cca} and Remark~\ref{rem:cca-kem} below. Under $\mathrm{tag} = (\mathrm{sid}, \mathrm{cid}, P_i, P_j)$ (encoded unambiguously, length $< 2^{B_0}$), $P_i$ sends $(\cm, c_0, c_1)$ with $c_b := \Enc_{\mathrm{cca}}(\pk_{\mathrm{cca}}, (h_{\bA_0}(\mathrm{tag}), d_b); \omega_b)$ and $c_{1-b} := \Enc_{\mathrm{cca}}(\pk_{\mathrm{cca}}, (h_{\bA_0}(\mathrm{tag}), 0^{L_d}); \omega_{1-b})$, and opens with $(b, d_b, \omega_b)$. The simulator sets $(\pk_{\mathrm{cca}}, \sk_{\mathrm{cca}}) \leftarrow \KeyGen_{\mathrm{cca}}$ and $y := G_2(s_y)$, equivocates honest commitments by encrypting both tagged openings, and extracts from a corrupted $P_i^*$ by decrypting $c'_0, c'_1$ (returning $\bot$ on replays of previously sent honest ciphertexts) to check whether each $c'_\beta$ yields a valid $\beta$-opening tagged with $h_{\bA_0}(\mathrm{tag}')$, setting $\hat{b} = 1$ if only $c'_1$ does and $\hat{b} = 0$ otherwise (and ignoring later openings to $b \ne \hat{b}$). Security follows by: (i)~switching $\pk_{\mathrm{cca}}$ to honest; (ii)~enabling extraction and rejecting openings to $b \ne \hat{b}$ (since $P_i \ne P_i^*$, this fails only if $y \in \im(G_2)$, $\rho$ is non-binding, or $h_{\bA_0}$ collides); (iii)~switching $y$ to $G_2(s_y)$ via PRG security; and (iv)~switching honest $b = 1$ commitments to the equivocal form via PRG security of $G$ on unopened entries, then switching each unopened $c_{1-b}$ to encrypt $(h_{\bA_0}(\mathrm{tag}), d_{1-b})$ via CCA-security (never querying the challenge ciphertext once issued, as replays return~$\bot$).

\begin{remark}[Two-message reusable-CRS UC-OT]
Using the polynomial-modulus $\LWE$ results of Section~\ref{sec:poly-lwe}, one can also build a \emph{two-message}, reusable-CRS, statically UC OT protocol for a fixed sender--receiver pair via~\cite{PVW08,MP12,GPV08}.
\end{remark}

\section{Lossy Trapdoor Functions and CCA-Secure Encryption}\label{sec:cca}

Still using only Theorem~\ref{thm:hs-lwe}, we construct a lossy trapdoor function (LTDF)~\cite{PW11} losing one-third of its input bits, and obtain CCA-secure PKE. We require inversion and lossiness on \emph{all} coins (strengthening~\cite{PW11}) to ensure perfect correctness.

\begin{definition}\label{def:ltdf}
Let $\nu(M), k(M) \ge 1$ be $\poly(M)$-bounded, deterministically $\poly(M)$-time computable integers with $k \le \nu$. A \emph{$(\nu, k)$-LTDF} is a tuple $(S_{\mathrm{inj}}, S_{\mathrm{loss}}, F, F^{-1})$ of strict-PPT algorithms ($F, F^{-1}$ deterministic) such that, for all $M \ge 2$: (i)~$F^{-1}(\mathrm{td}, F(s, x)) = x$ for every $(s, \mathrm{td})$ in the support of $S_{\mathrm{inj}}(1^M)$ and every $x \in \{0,1\}^\nu$; (ii)~$\lvert F(s, \{0,1\}^\nu) \rvert \le 2^{\nu - k}$ for every $s$ in the support of $S_{\mathrm{loss}}(1^M)$; and (iii)~for every strict-PPT $D$, $\lvert \Pr[D(1^M, s_{\mathrm{inj}}) = 1] - \Pr[D(1^M, s_{\mathrm{loss}}) = 1] \rvert$ is negligible, where $s_{\mathrm{inj}}$ is the first output of $S_{\mathrm{inj}}(1^M)$ and $s_{\mathrm{loss}} \leftarrow S_{\mathrm{loss}}(1^M)$.
\end{definition}

\begin{construction}[A $(3d, d)$-LTDF; cf.~\cite{PW11}]\label{con:ltdf}
For $M \ge 2$ and $(q, m, \sigma)$ as in~\eqref{eq:hs-params}, put $d := M \log q = 32 M^2 < m$ (so $q^M = 2^d$), $s_{16} := q/16$, and $B_E := \lfloor (s_{16}/2 - 1)/(4d) \rfloor \ge 1$. Identify $\{0,1\}^{3d}$ with $\{-4, \dots, 3\}^d$ (encoding each $x_i + 4$ in $3$ bits) and $\ZZ_q^M \times \{0, \dots, 15\}^d$ with $\{0,1\}^{160 M^2}$.
\begin{itemize}[nosep]
  \item $S_{\mathrm{inj}}(1^M)$: Draw $\bA \getsr \ZZ_q^{d \times M}$, $\bS \getsr \ZZ_q^{M \times d}$, and $\bE \in [-B_E, B_E]^{d \times d}$ with i.i.d.\ entries drawn as $\nint{N(0, q^2\sigma^2)}$ (via Lemma~\ref{lem:hs-samplers}(b), replacing entries with $\lvert E_{i,j} \rvert > B_E$ by $0$). Output $s := (\bA,\, \bA\bS + \bE + \frac{q}{8}\bI_d \bmod q)$ and $\mathrm{td} := \bS$.
  \item $S_{\mathrm{loss}}(1^M)$: Sample $\bA, \bS, \bE$ identically and output $s := (\bA,\, \bA\bS + \bE \bmod q)$.
  \item $F((\bA, \bB), \bx)$: Output $(\by_0, \by_1) := (\bx\bA \bmod q,\, \rnd_{16}(\bx\bB \bmod q))$.
  \item $F^{-1}(\bS, (\by_0, \by_1))$: Compute $\rnd_8((s_{16}\by_1 - \by_0\bS) \bmod q)$ and take each coordinate's unique representative in $\{-4, \dots, 3\}$ modulo $8$.
\end{itemize}
\end{construction}

\begin{theorem}\label{thm:ltdf}
For every fixed rational $0 < \kappa < 1$, under $\HS(\kappa)$, Construction~\ref{con:ltdf} is a $(3d, d)$-LTDF with $d = 32 M^2$. Moreover, both $s_{\mathrm{inj}}$ and $s_{\mathrm{loss}}$ are computationally indistinguishable from a uniform string in $\{0,1\}^{d(M+d)\log q}$.
\end{theorem}
\begin{proof}
For every $\bx \in \{-4, \dots, 3\}^d$ and $\bE \in [-B_E, B_E]^{d \times d}$, we have $\|\bx\bE\|_\infty \le 4 d B_E < s_{16}/2$ (and $32 \mid q$ for $M \ge 2$). In injective mode, $\bx\bB \equiv \by_0\bS + \frac{q}{8}\bx + \bx\bE \pmod q$, so Lemma~\ref{lem:rounding}(iii) ($\ell = 3$) recovers $\bx \bmod 8$, hence $\bx$. In lossy mode, $\by_0 \in \ZZ_q^M$ takes at most $q^M = 2^d$ values, and for each fixed $\by_0$, $\bx\bB \equiv \by_0\bS + \bx\bE \pmod q$ implies by Lemma~\ref{lem:rounding}(ii) that each coordinate of $\by_1$ takes at most $2$ values; thus the image has size at most $2^d \cdot 2^d = 2^{2d}$.

For pseudorandomness, $B_E = \Theta(q/M^2)$ and $\sigma = M^{-3}$ give $B_E/(q\sigma) = \Omega(M)$, so for $Z \sim N(0, q^2\sigma^2)$, $\Pr[\lvert \nint{Z} \rvert > B_E] \le \Pr[\lvert Z \rvert \ge B_E + 1/2] = 2^{-\Omega(M^2)}$. Combining with our sampling convention yields $\TV(s_{\mathrm{loss}}, \cD_{\LWE}^{(d, d)}) = 2^{-\Omega(M^2)}$. By Lemma~\ref{lem:multi-col} ($d_0 = k_0 = d < m$) and Theorem~\ref{thm:hs-lwe}, $s_{\mathrm{loss}}$ is computationally indistinguishable from $\cD_U^{(d, d)}$ (a uniform string of $d(M+d)\log q$ bits). Adding the fixed matrix $\frac{q}{8}\bI_d$ (modulo~$q$) to the second component maps $s_{\mathrm{loss}}$ to $s_{\mathrm{inj}}$ and preserves $\cD_U^{(d, d)}$, so $s_{\mathrm{inj}}$ is also pseudorandom; indistinguishability of $s_{\mathrm{inj}}$ and $s_{\mathrm{loss}}$ follows by the triangle inequality.
\end{proof}

\noindent (Replacing $\ell = 3$ by any fixed $\ell \ge 3$, with $p = 2^{\ell+1}$, domain $\{-2^{\ell-1}, \dots, 2^{\ell-1}-1\}^d$, and $B_E = \lfloor (q/2^{\ell+2} - 1)/(2^{\ell-1} d) \rfloor$, similarly gives an $(\ell d, (\ell - 2)d)$-LTDF for all sufficiently large $M$.)

\medskip
Mol and Yilek~\cite{MY10} (building on~\cite{RS09}) show that any LTDF losing even an inverse-polynomial fraction of a bit implies CCA-secure PKE. To confirm perfect correctness, uniform strict-PPT security, and pseudorandom public keys (used in Section~\ref{sec:ot-mal}), we sketch a direct instantiation.

\begin{corollary}[CCA-secure PKE]\label{cor:cca}
Let $\mulen(M) := 16 M^2$. For every fixed rational $0 < \kappa < 1$, under $\HS(\kappa)$, there is a strict-PPT, perfectly correct (for all $M \ge 2$), CCA-secure PKE scheme with message space $\{0,1\}^{\mulen(M)}$ whose public key is computationally indistinguishable from a uniform bit string (and whose $\Enc$ uses fixed-length coins and is defined on every string of length~$\lvert \pk \rvert$).
\end{corollary}
\begin{proof}[Proof sketch]
First, combining Lamport's scheme~\cite{Lam79} with $H_{\bA_0}$ and $h_{\bA_0}$ from Section~\ref{sec:blocks} (using a shared, uniform $\bA_0 \in \ZZ_q^{m \times M}$) yields a strongly unforgeable one-time signature scheme $(\SigGen, \Sign, \Ver)$ for message space $\{0,1\}^{< 2^{B_0}}$ with public-key length $L_{\vk} = m K_0 + 2 K_0^2 = O(M^4)$, perfect correctness, and deterministic $\Sign$ and $\Ver$. 
Next (cf.~\cite{MY10,RS09}), put $s_0 := \lceil \log(4 L_{\vk}) \rceil$, $Q_0 := 2^{s_0}$, $u := \lceil L_{\vk}/s_0 \rceil$, $t := 4u \le Q_0$, $r := 3u$, and $w := \lfloor 3d/s_0 \rfloor$; for all $M \ge 2$, $3 s_0 < 16 M^2 = d/2$, $w \ge 1$, and $u \ge 2$. Construct $\FF_{Q_0} = \FF_2[X]/(R(X))$ using the lexicographically first monic irreducible polynomial $R$ of degree $s_0$ (found in deterministic $\poly(Q_0) = \poly(M)$ time by exhaustive search), and fix distinct $\alpha_1, \dots, \alpha_t \in \FF_{Q_0}$. Let $\mathrm{RS} : \{0,1\}^{L_{\vk}} \to \FF_{Q_0}^t$ evaluate the polynomial of degree $< u$ encoding $\vk$ (zero-padded to $u s_0$ bits) at $\alpha_1, \dots, \alpha_t$, so $\mathrm{RS}(\vk)$ and $\mathrm{RS}(\vk')$ differ in at least $t - u + 1 = 3u + 1 > r$ positions for all distinct $\vk, \vk' \in \{0,1\}^{L_{\vk}}$. Let $\iota : \FF_{Q_0}^w \hookrightarrow \{0,1\}^{3d}$ append $3d - w s_0$ zeros.

Using Construction~\ref{con:ltdf}, $\KeyGen(1^M)$ samples $(s_{i,\beta}, \mathrm{td}_{i,\beta}) \leftarrow S_{\mathrm{inj}}(1^M)$ for $(i, \beta) \in [t] \times \FF_{Q_0}$ and $\bH \getsr \FF_2^{r w s_0 \times \mulen}$, outputting $\pk := ((s_{i,\beta}), \bH)$ and $\sk := (\pk, (\mathrm{td}_{i,\beta}))$. To encrypt $\mu \in \{0,1\}^{\mulen}$, draw $(\vk, \sk_{\mathrm{sig}}) \leftarrow \SigGen(1^M)$ and uniform $\bp \in (\FF_{Q_0}[X]_{<r})^w \cong \FF_2^{r w s_0}$, set $\gamma := \mathrm{RS}(\vk)$, $y_i := F(s_{i,\gamma_i}, \iota(\bp(\alpha_i)))$ ($i \in [t]$), $c := \mu \oplus (\bp\bH \bmod 2)$, and $\msg := (y_1, \dots, y_t, c)$ (length $< 2^{B_0}$ for all $M \ge 2$), and output $(\vk, \msg, \Sign(\sk_{\mathrm{sig}}, \msg))$. To decrypt $(\vk, y_1, \dots, y_t, c, \tau)$, verify $\tau$, set $\gamma := \mathrm{RS}(\vk)$, invert $y_1, \dots, y_r$ under $\mathrm{td}_{i,\gamma_i}$ (checking membership in $\im(\iota)$), interpolate the unique $\bp \in (\FF_{Q_0}[X]_{<r})^w$, check $F(s_{i,\gamma_i}, \iota(\bp(\alpha_i))) = y_i$ for all $i \in [t]$, and output $c \oplus (\bp\bH \bmod 2)$ (else $\bot$).

Perfect correctness is immediate, and $\pk$ is pseudorandom by a $t Q_0$-step hybrid using Theorem~\ref{thm:ltdf}. For CCA-security, draw $(\vk^*, \sk_{\mathrm{sig}}^*)$ upfront and put $\gamma^* := \mathrm{RS}(\vk^*)$: (1)~reject decryption queries with $\vk = \vk^*$ (by strong unforgeability); (2)~for $\vk \ne \vk^*$, invert the first $r$ indices with $\gamma_i \ne \gamma^*_i$ instead of $[r]$ (identical, since every $s_{i,\beta}$ is injective and any $r$ values uniquely determine $\bp$); and (3)~replace each $s_{i,\gamma^*_i}$ with a lossy key (by Theorem~\ref{thm:ltdf}, as $\mathrm{td}_{i,\gamma^*_i}$ is unused). Conditioned on $(\vk^*, \sk_{\mathrm{sig}}^*)$, all $s_{i,\beta}$, and $(\mathrm{td}_{i,\beta})_{\beta \ne \gamma^*_i}$, the challenge tuple $Y^* = (y_1^*, \dots, y_t^*)$ takes at most $2^{2td}$ values. Applying~\eqref{eq:lhl} on each fiber $S_y = \{\bp : Y^*(\bp) = y\}$ and Cauchy--Schwarz over $y$ yields $\TV((\bH, Y^*, \bp^*\bH \bmod 2), (\bH, Y^*, U(\FF_2^{\mulen}))) \le \frac{1}{2}\sqrt{2^{\mulen + 2td - r w s_0}} \le 2^{-8 M^2}$, since $r w s_0 - 2td > 3u(3d - s_0) - 8ud = u(d - 3s_0) > 16 u M^2 \ge 32 M^2$.
\end{proof}

\begin{remark}[Longer messages]\label{rem:cca-kem}
For any $\poly(M)$-bounded, deterministically $\poly(M)$-time computable length $L_{\msg}(M)$, run Corollary~\ref{cor:cca} at $M_1(M) := M + \max_{2 \le j \le M} \lceil \sqrt{L_{\msg}(j)} \rceil$ (zero-padding messages to $16 M_1(M)^2$ bits and checking the padding on decryption). Since $M_1$ is strictly increasing with $M_1(M) \ge M$, a uniform reduction on input $1^{M'}$ simply scans $M \in \{2, \dots, M'\}$ for $M_1(M) = M'$ (outputting $0$ if none exists) and preserves advantage $M^{-B} \ge (M')^{-B}$, retaining perfect correctness and pseudorandom public keys. Arbitrary variable-length messages under one key then follow by standard KEM/DEM hybrid encryption~\cite{CS03} (encapsulating a PRG seed and a one-time MAC key).
\end{remark}

\section{Generalized Parameters and Polynomial-Modulus \texorpdfstring{$\LWE$}{LWE}}\label{sec:poly-lwe}

We now strengthen Theorem~\ref{thm:hs-lwe}---under the \emph{same} assumption $\HS(\kappa)$, with the same constant $C = C_0 + 4$---to unbounded-sample, polynomial-modulus decision $\LWE$ with any fixed polynomial modulus-to-noise ratio. In Section~\ref{sec:gen-lemma}, we extend the reduction of~\cite{HS26pke} to arbitrary fixed polynomial bounds on $m$, $1/\sigma$, and $\log q$ (for $q = 2^{d_q} \ge 2^M$), with $C = C_0 + 4$ independent of the exponents. In Section~\ref{sec:mod-switch}, we reduce exponential-modulus $\LWE$ to polynomial-modulus $\LWE$ via dimension expansion and modulus switching (cf.~\cite{BLPRS13}); because $C$ does not depend on the exponents in Proposition~\ref{prop:gen-lwe}, we may choose $m$ and $1/\sigma$ to depend on the distinguisher's running time, obtaining hardness for an \emph{unbounded} polynomial number of samples. Section~\ref{sec:lwe-variants} records three standard variants.

\subsection{Relaxing the Parameters of Hair and Sahai}\label{sec:gen-lemma}

\begin{proposition}[Arbitrary fixed polynomial $m$, $1/\sigma$, and $\log q$]\label{prop:gen-lwe}
Fix integers $c_1, c_2, c_3 \ge 1$, and let $d_q(M), m(M) \in \ZZ$ and $\sigma(M) \in \QQ$ be deterministically $\poly(M)$-time computable on input $1^M$ such that, for all sufficiently large $M$,
\begin{equation}\label{eq:gen-params}
  q = 2^{d_q}, \qquad M \le d_q \le M^{c_3}, \qquad 1 \le m \le M^{c_1}, \qquad M^{-c_2} \le \sigma \le 1.
\end{equation}
For every fixed rational $0 < \kappa < 1$, under $\HS(\kappa)$ (with the same constant $C = C_0 + 4$), there is no successful strict-PPT distinguisher against $(\cD_{\LWE}(M, m, q, \sigma), \cD_U(M, m, q))$.
\end{proposition}

The reason $C = C_0 + 4$ does not change is straightforward. In~\cite{HS26pke}, the $\LWE$ distinguisher enters solely through the \emph{Dense Sublattice Lemma}~\cite[Lemma~4.2]{HS26pke}, which uses a distinguisher of advantage $\ge M^{-B}$ across $k$ levels ($1 \le k \le J := \lceil \log(M+2) \rceil$) to find a $\Gamma(p)$-dense primitive sublattice of a rank-$p$ lattice ($p \le M/k$, bit length $b_0$, $\lambda_1 \le 1$) in time $M^{O_B(k)}\poly(b_0)$, with $\Gamma(p) \le C_B \sqrt{p}\, J^3 M^{3/k}$. Relaxing~\cite[Equation~(4.1)]{HS26pke} to~\eqref{eq:gen-params} raises the per-level accuracy parameter to a larger fixed power of $M$ and replaces $M^{3/k}$ (from $\sigma \ge M^{-3}$) by $M^{c_2/k}$, while $q \ge 2^M$ keeps all sampling errors $2^{-\Omega(M)}$. In the outer reduction~\cite[Section~6]{HS26pke}, multiplying $k$ by $c_2$ cancels $c_2$ in $M^{c_2/k}$ and scales the running-time exponent $O(n^{1-\kappa}(\ln n)^{C_0+3})$ only by a constant, which is absorbed by the spare $\ln n$ factor in $C = C_0 + 4$.

\begin{proof}
Suppose a strict-PPT distinguisher $D$ satisfies $\Adv(D; M) \ge M^{-B}$ for a fixed integer $B \ge 1$ and infinitely many (\emph{good}) $M$. Enlarging $c_3$ if needed, $d_q(M), m(M), \sigma(M)$ are computable from $1^M$ in time at most $M^{c_3}$ (so in particular $\bitlen(\sigma(M)) \le M^{c_3}$) for all large $M$. Put $J := \lceil \log(M+2) \rceil$.

\medskip\noindent\emph{Part 1: Generalizing the Dense Sublattice Lemma.}
We check every place where~\cite[Equation~(4.1)]{HS26pke} enters~\cite[Section~5]{HS26pke} (for $1 \le k \le J$, $1 \le p \le M/k$, and large $M$ satisfying~\eqref{eq:gen-params}), obtaining~\cite[Lemma~4.2]{HS26pke} with a nondecreasing integer threshold
\begin{equation}\label{eq:gen-gamma}
  \Gamma(p) \le C_{B, c_1, c_2}\sqrt{p}\, J^3 M^{c_2/k}
\end{equation}
and worst-case running time $M^{O_{D, B, c_1, c_2, c_3}(k)}\poly(b_0)$:
\begin{itemize}[leftmargin=*]
  \item \emph{Precision parameters~\cite[Equation~(5.1)]{HS26pke}:} Replace $A_0$ by $A_0 := M^{1000(B + c_1 + c_2 + 1)}$, keeping $W = A_0^{k+1}$, $\theta_i = A_0^{-1-i}$, $s = \lceil \sqrt{C_{\mathrm{HS}}(kp + 1 + \lceil \log W \rceil)} \rceil$, $T = \lceil C_{\mathrm{HS}}\sqrt{\lceil \log W \rceil} \rceil$, and $\epsilon = W^{-200}$ for a sufficiently large absolute integer $C_{\mathrm{HS}}$. Then $\log W = O_{B, c_1, c_2}(J^2)$, $s = O_{B, c_1, c_2}(\sqrt{p}\, J)$, $T = O_{B, c_1, c_2}(J)$, and (since $kp \le M$) $s, T \le M$ for all large $M$.

  \item \emph{Base case~\cite[Lemma~5.1]{HS26pke}:} Narrow the event on $x = V/\sigma^2$ to $\lvert x - 1 \rvert \le M^{-B - c_1 - 5}$. Each $m$-row batch then lies within statistical distance $O(m/(q\sigma) + m\lvert x - 1 \rvert) = O(M^{c_1 + c_2} 2^{-M} + M^{-B-5}) = o(M^{-B})$ of $\cD_{\LWE}(M, m, q, \sigma)$, so the conditional statistic is at least $M^{-2B}/4$ on large good $M$. Since $h_0 := s^2 \le M^2$ and $B + c_1 + 5 > 2$, this interval stays within $3/h_0$ of the mode $1 - 2/h_0$ of $\chi^2_{h_0}/h_0$, where the density is $\Omega(1)$; hence $\Phi_{\ZZ}(\sigma^2) = \Omega(M^{-3B - c_1 - 5}) \ge \theta_0$.

  \item \emph{Smoothing and curvature~\cite[Sections~5.2--5.3]{HS26pke}:} For large $M$, $2m + 1 \le 3 M^{c_1} \le W$, so $\epsilon^2/(2m+1)^2 \ge W^{-402}$, while $\rk(X/X') \le kp + 1 \le M^2$. Choosing the absolute integer $C_{\mathrm{HS}}$ large enough yields both~\cite[Equation~(5.3)]{HS26pke} and~\cite[Equation~(3.6)]{HS26pke} with error $\le \epsilon^2/(2m+1)^2$, giving~\cite[Lemma~5.2]{HS26pke} across the $2m$ rows. Section~5.3 does not invoke $m, q, \sigma$ directly.

  \item \emph{Scales, updates, and stopping~\cite[Section~5.4, Equation~(5.6)]{HS26pke}:} We have $g = 2^{\lceil \log(16T/\sigma)/k \rceil} \le 2(16T)^{1/k} M^{c_2/k}$, so $\Gamma(p) = 16 T s g$ satisfies~\eqref{eq:gen-gamma} and is nondecreasing in $p$. Since $g^k \le 2^k \cdot 16T/\sigma$ and $2^k \le 2(M+2)$, the scales $e_i = \sigma g^{i-1}/(4Ts)$ satisfy $\frac{1}{4} M^{-c_2 - 2} \le e_i \le 8(M+2)$. On a rank-$f$ summand ($f \le p \le M$), the Schur form has minimum $\ge e_i 2^{-p/3}/\sqrt{8}$ (or $\sigma$ at $i = 0$), so Minkowski's theorem bounds $\ln(\det^2)$ below by $-O(p^2 + f c_2 \ln M) = -O(M^2)$ for large $M$ (with upper bound $O(M^2)$), preserving the $M^6/\delta$ update cap. The derivative bound $O((s^2 f)^2) \le M^{30}$, grid parameter $\lceil 20\log W \rceil \le M$, and stopping bounds at $i = 0$, $1 \le i < k$, and $i = k$ are unchanged.

  \item \emph{Bit complexity and sampling~\cite[Section~5.4.2]{HS26pke}:} Because $e_i, e_i^{-1}, \sigma^{-1} = M^{O(c_2)} \le W$ and $\bitlen(\sigma) \le M^{c_3}$, stored Gram matrices and their inverses retain norms $\le 2^{\poly(W, b_0)}$ and bit lengths $\poly(W, M^{c_3}, b_0)$. Each queried form $\bG$ dominates $M^{-O(c_2)}$ times the orthogonal sum of the original summand forms (Gram--Schmidt lengths $\ge 2^{-2p/3}$). Since $p \le M \le d_q$, we have $\frac{3}{4} d_q - \frac{2}{3} p \ge \frac{M}{12} \gg c_2 \log M$, so for large $M$ all primal Gram--Schmidt lengths under any metric dominating $\bG/4$ stay $\ge 2^{-3d_q/4}$, giving $q/l \ge 2^{d_q/4}$ in the reversed dual basis. Over $2m$ rows, the sampling, covariance-rounding, and invertible-matrix-cap errors total $O(m M(2^{-8M} + 2^{-d_q/4} + e^{-\Omega(M^4)})) + (3/4)^{M^2} = o(W^{-100})$ (as $\log W = O_{B, c_1, c_2}(J^2) = o(M)$), and the covariance-concentration and real-row-rounding failure probabilities are also $o(W^{-100})$. Since $D$ runs in time polynomial in its input length $O(m M d_q)$, the total time is $\poly(W, M^{c_1 + c_3}, b_0) = M^{O_{D, B, c_1, c_2, c_3}(k)}\poly(b_0)$.
\end{itemize}

\medskip\noindent\emph{Part 2: The outer reduction.}
Because $\Gamma$ is a nondecreasing integer threshold bounded by $M^{O(c_2)}$, the search procedure of~\cite[Theorem~6.2]{HS26pke} carries over unchanged using Part~1. In~\cite[Section~6.6, Equation~(6.5)]{HS26pke}, with $\ell = \lceil \log(n+2) \rceil$ and $h = \lfloor \log M \rfloor$, set $k := 128 c_2 \ell$ (instead of $128\ell$), leaving $t = \lfloor h/(4\ell) \rfloor$ and $U_\nu(n) = \lceil n^\nu \rceil (2\ell)^{C_0 + 2}$ unchanged. Choose the rank cutoff large enough that every $M$ in $8 U_{1-\kappa}(n) \le h \le C_1 U_{1-\kappa}(n)$ (for the fixed integer $C_1$ of~\cite[Theorem~6.10]{HS26pke}) is large enough for~\eqref{eq:gen-params} and Part~1. Then $k \le J = O(h) = o(n)$, $k R \le k\sqrt{M} \le M$ (for $R = \binom{n+t}{t} - 1 \le \sqrt{M}$), and since $\ln M < (h+1)\ln 2 \le 4\ell(t+1)\ln 2$, \eqref{eq:gen-gamma} gives, for all $1 \le r \le R$ and large $n$,
\[
  \ln\frac{\Gamma(r)}{\sqrt{r}}
  \le O_{B, c_1, c_2}(\ln n) + \frac{c_2 \ln M}{128 c_2 \ell}
  \le O_{B, c_1, c_2}(\ln n) + \frac{4\ln 2}{128}(t + 1) \le t,
\]
preserving~\cite[Equation~(6.7)]{HS26pke}. Repeating the proofs of~\cite[Theorems~6.9 and~6.10]{HS26pke} ($\rho = 1$, $a = 2$, $P = 2$) and~\cite[Section~6.8]{HS26pke} yields a uniform randomized algorithm solving $n^\kappa$-$\GapSVP$ with error $\le 1/4$ at infinitely many ranks $n$ in worst-case time (as $M^{O(k)} = 2^{O(h\ell)}$ and $h\ell = O(n^{1-\kappa}(\ln n)^{C_0+3})$)
\[
  2^{O_{D, B, c_1, c_2, c_3, \kappa}(n^{1-\kappa}(\ln n)^{C_0 + 3})}\poly(b)
  \le 2^{n^{1-\kappa}(\ln n)^{C_0 + 4}}\poly(b)
\]
for all large $n$ (and $\poly(b)$ for the finitely many smaller $n$), contradicting $\HS(\kappa)$.

Finally, using the same $k = 128 c_2 \ell$ over $8 U_{1-\kappa}(n) \le h \le C_1 U_{\rho(1-\kappa)}(n)$ (with $C_1$ depending on $\rho, a, \kappa$) lifts~\cite[Theorem~6.10]{HS26pke} for general $(\rho, a)$, and using $k = 128 c_2 \ell$ in~\cite[Section~4.2]{HS26pke} lifts~\cite[Theorem~4.8]{HS26pke} at time $2^{n^\beta (\ln n)^3}$, establishing Remark~\ref{rem:hs-variants}(ii)--(iii).
\end{proof}

\subsection{Reduction to Polynomial-Modulus Decision \texorpdfstring{$\LWE$}{LWE}}\label{sec:mod-switch}

\begin{theorem}[Unbounded-sample, polynomial-modulus $\LWE$]\label{thm:poly-lwe}
Fix an integer $c_p \ge 2$, and let $p(N) \in \ZZ$ and $\sigma'(N) \in \QQ$ be deterministically $\poly(N)$-time computable on input $1^N$ such that, for all sufficiently large $N$,
\[
  2 \le p(N) \le N^{c_p} \qquad \text{and} \qquad \frac{N}{p(N)} \le \sigma'(N) \le 1.
\]
For every fixed rational $0 < \kappa < 1$, under $\HS(\kappa)$, no strict-PPT oracle distinguisher $\cD(1^N)$ has non-negligible advantage in distinguishing (i)~an $\LWE$ oracle that draws a single $\bs \getsr \ZZ_p^N$ and answers each query with $(\ba, \ba\bs^\top + e \bmod p)$ for fresh independent $\ba \getsr \ZZ_p^N$ and $e \sim \nint{N(0, (p\sigma')^2)}$, from (ii)~a uniform oracle returning fresh $(\ba, u) \getsr \ZZ_p^N \times \ZZ_p$. (We call a distinguisher with non-negligible advantage \emph{successful}.)
\end{theorem}

The proof proceeds in three modular steps (the first two adapting~\cite{BLPRS13}). First, Lemma~\ref{lem:bin-lwe} converts $\LWE$ in dimension $M$ modulo $q = 2^{32M}$ into $\LWE$ in dimension $N_0 := 64 M^2 = 2 M \log q$ (still modulo $q$) whose secret $\bx \in \{0,1\}^{N_0}$ is uniform of fixed Hamming weight $N_0/2$. Second, Lemmas~\ref{lem:rand-round} and~\ref{lem:mod-switch} switch the modulus from $q$ to $p$ (and pad the dimension to any $N \in [N_0, 144 M^2]$) via discrete-Gaussian rounding of the matrix entries; because $\|\bx\|_2^2 = N_0/2$ is \emph{fixed}, the induced rounding error has secret-independent variance $M^2 N_0 / 2 = N_0^2 / 128 \le (p\sigma')^2 / 128$, which we top up with fresh Gaussian noise to reach variance $(p\sigma')^2$ before re-randomizing the secret. Third, to cover all dimensions $N$ uniformly, we partition $\ZZ_{\ge 256}$ into intervals $I_M := [64 M^2, 64(M+1)^2) \cap \ZZ$ and empirically pick the best $N^* \in I_M$ and the sign of $\cD$'s advantage using self-generated samples.

Throughout this subsection, for $M \ge 2$ we write $q := 2^{32M}$, $N_0 := 64 M^2$, and
\[
  \cX_M := \Bigl\{\bx \in \{0,1\}^{N_0} : \sum_{j=1}^{N_0} x_j = \frac{N_0}{2}\Bigr\},
\]
so $\lvert \cX_M \rvert = \binom{N_0}{N_0/2} \ge 2^{N_0}/(N_0 + 1)$ and $\|\bx\|_2^2 = N_0/2$ for all $\bx \in \cX_M$. For $m_0 \ge 1$ and $\tau > 0$, let $\cD_{\mathrm{bin}}(M, m_0, \tau)$ denote $(\bB, \bB\bx^\top + \nint{\tilde{\be}}^\top \bmod q)$ for independent $\bB \getsr \ZZ_q^{m_0 \times N_0}$, $\bx \getsr \cX_M$, and $\tilde{\be} \sim N(\bzero, q^2\tau^2 \bI_{m_0})$.

\begin{lemma}[Fixed-weight binary-secret $\LWE$]\label{lem:bin-lwe}
Fix integers $c_1, c_2 \ge 1$, and let $m_0(M) \in \ZZ_{\ge 1}$ and $\sigma(M) \in \QQ$ be deterministically $\poly(M)$-time computable on input $1^M$. Put $\beta := 4 M \lceil \sqrt{m_0 N_0} \rceil \sigma$ and $\tau := \sqrt{\sigma^2 + \beta^2}$, and assume $m_0 \le M^{c_1}$, $\sigma \ge M^{-c_2}$, and $\beta \le 1$ for all sufficiently large $M$. For every fixed rational $0 < \kappa < 1$, under $\HS(\kappa)$, no strict-PPT algorithm $\cT$ distinguishes $\cD_{\mathrm{bin}}(M, m_0, \tau)$ from $U(\ZZ_q^{m_0 \times N_0} \times \ZZ_q^{m_0})$ with non-negligible advantage.
\end{lemma}
\begin{proof}
Work at $M \ge 2$ large enough that $m_0 \le M^{c_1}$ and $1/q \le M^{-c_2} \le \sigma \le \beta \le 1$ (for smaller $M$, the reductions below output $0$). Note that $U(\cX_M)$ is sampled in strict-PPT as the indicator of a uniform $(N_0/2)$-subset of $[N_0]$ via our sampling convention. With independent $\bA \getsr \ZZ_q^{m_0 \times M}$, $\bS \getsr \ZZ_q^{M \times N_0}$, $\bE \in \ZZ^{m_0 \times N_0}$ (i.i.d.\ $\nint{N(0, q^2\sigma^2)}$), $\be_1 = \nint{\tilde{\be}_1}$ for $\tilde{\be}_1 \sim N(\bzero, q^2\sigma^2 \bI_{m_0})$, $\be_2 \sim N(\bzero, q^2\beta^2 \bI_{m_0})$, $\bu \getsr \ZZ_q^M$, and $\bw \getsr \ZZ_q^{m_0}$, define hybrids (all reduced modulo $q$):
\begin{align*}
  J_0 &:= (\bB,\, \bB\bx^\top + \nint{\tilde{\be}}^\top), &
  J_1 &:= (\bB,\, \bB\bx^\top + \be_1^\top + \nint{\be_2}^\top), \\
  J_2 &:= (\bA\bS + \bE,\, (\bA\bS + \bE)\bx^\top + \be_1^\top + \nint{\be_2}^\top), &
  J_3 &:= (\bA\bS + \bE,\, \bA\bu^\top + \be_1^\top + \nint{\bE\bx^\top + \be_2^\top}), \\
  J_4 &:= (\bA\bS + \bE,\, \bw^\top + \bE\bx^\top + \nint{\be_2}^\top), &
  J_5 &:= U(\ZZ_q^{m_0 \times N_0} \times \ZZ_q^{m_0}).
\end{align*}
Put $p_r := \Pr[\cT(1^M, J_r) = 1]$; below $D_1, D_2, D_3$ are strict-PPT distinguishers for $(M, m_0, q, \sigma)$:
\begin{itemize}[leftmargin=*]
  \item \emph{$J_0 \to J_1$:} We have $\be_1 + \nint{\be_2} = \nint{\be_1 + \be_2}$ and $\tilde{\be}_1 + \be_2 \sim \tilde{\be}$. Writing $e_{1,i} = \tilde{e}_{1,i} + \delta_i$ ($\lvert \delta_i \rvert \le 1/2$), conditioned on $\tilde{e}_{1,i}$ we have $\TV(e_{2,i} + \delta_i, e_{2,i}) \le 1/(2q\beta)$, so $\TV(J_0, J_1) \le m_0/(2q\beta) = 2^{-\Omega(M)}$.

  \item \emph{$J_1 \to J_2$:} Given $(\bA, \bB)$ from $\cD_U^{(m_0, N_0)}$ or $\cD_{\LWE}^{(m_0, N_0)}$, discard $\bA$, sample $\bx, \be_1, \nint{\be_2}$, and run $\cT$ on $(\bB, \bB\bx^\top + \be_1^\top + \nint{\be_2}^\top \bmod q)$. Lemma~\ref{lem:multi-col} yields $D_1$ with $\lvert p_1 - p_2 \rvert \le N_0\,\Adv(D_1; M) + 2^{-\Omega(M^2)}$.

  \item \emph{$J_2 \to J_3$:} Since $\bE\bx^\top \in \ZZ^{m_0}$, the second component of $J_2$ is $\bA(\bS\bx^\top) + \be_1^\top + \nint{\bE\bx^\top + \be_2^\top} \bmod q$. Each entry of $\bE$ satisfies $\Pr[\lvert E_{i,j} \rvert > M q\sigma] \le \Pr[\lvert N(0,1) \rvert \ge M - 1/2] \le 2 e^{-M^2/4}$. Fix any $\bE$ with $\max_{i,j} \lvert E_{i,j} \rvert \le M q\sigma$; then every $\bx \in \cX_M$ has $\|\bE\bx^\top\|_2^2 \le m_0 (N_0 M q\sigma)^2 \le \frac{N_0}{16}(q\beta)^2$. Let $\phi$ be the density of $N(\bzero, (q\beta)^2 \bI_{m_0})$, so $\by := \bE\bx^\top + \be_2^\top$ has density $p_{\by}(\by) = \lvert \cX_M \rvert^{-1}\sum_{\bx \in \cX_M} \phi(\by - \bE\bx^\top) > 0$, and $\bx \mid \by$ has collision probability $\sum_{\bx} \phi(\by - \bE\bx^\top)^2 / (\lvert \cX_M \rvert p_{\by}(\by))^2$. Applying~\eqref{eq:lhl} to $\bx \mapsto \bS\bx^\top \bmod q$ given $\by$, integrating against $p_{\by}(\by)\, d\by$, and applying Cauchy--Schwarz against $\phi(\by)$ gives
  \begin{align*}
    \TV\bigl((\bS, \bS\bx^\top \bmod q, \by),\, (\bS, \bu^\top, \by)\bigr)
    &\le \frac{\sqrt{q^M}}{2\lvert \cX_M \rvert} \int_{\RR^{m_0}} \sqrt{\phi(\by)} \sqrt{\sum_{\bx \in \cX_M} \frac{\phi(\by - \bE\bx^\top)^2}{\phi(\by)}}\, d\by \\
    &\le \frac{\sqrt{q^M}}{2\lvert \cX_M \rvert} \left(\sum_{\bx \in \cX_M} \int_{\RR^{m_0}} \frac{\phi(\by - \bE\bx^\top)^2}{\phi(\by)}\, d\by\right)^{1/2} \\
    &= \frac{\sqrt{q^M}}{2\lvert \cX_M \rvert} \left(\sum_{\bx \in \cX_M} e^{\|\bE\bx^\top\|_2^2 / (q\beta)^2}\right)^{1/2}
    \le \frac{1}{2}\sqrt{\frac{q^M e^{N_0/16}}{\lvert \cX_M \rvert}},
  \end{align*}
  using the 1D identity $\int_{\RR} \phi_s(t - \mu)^2 / \phi_s(t)\, dt = e^{\mu^2/s^2}$ for the $N(0, s^2)$ density $\phi_s$ (as $2(t-\mu)^2 - t^2 = (t - 2\mu)^2 - 2\mu^2$). Since $q^M = 2^{32M^2}$, $e^{N_0/16} = e^{4M^2} < 2^{8M^2}$, and $\lvert \cX_M \rvert \ge 2^{64M^2}/(N_0 + 1)$, the ratio inside the square root is at most $(64M^2 + 1) 2^{-24M^2} < 2^{-20M^2}$. By independence of $(\bA, \be_1)$, data processing, and a union bound over $\bE$, $\TV(J_2, J_3) \le 2 m_0 N_0 e^{-M^2/4} + 2^{-10M^2} = 2^{-\Omega(M^2)}$.

  \item \emph{$J_3 \to J_4$:} $D_2(1^M, \bA, \bc^\top)$ samples $\bS, \bE, \nint{\be_2}, \bx$ and runs $\cT$ on $(\bA\bS + \bE,\, \bc^\top + \bE\bx^\top + \nint{\be_2}^\top) \bmod q$, giving $\lvert p_3 - p_4 \rvert \le \Adv(D_2; M) + 2^{-\Omega(M^2)}$.

  \item \emph{$J_4 \to J_5$:} In $J_4$, the second component is uniform and independent of $\bA\bS + \bE \bmod q$, so Lemma~\ref{lem:multi-col} yields $D_3$ with $\lvert p_4 - p_5 \rvert \le N_0\,\Adv(D_3; M) + 2^{-\Omega(M^2)}$.
\end{itemize}
Hence $\lvert p_0 - p_5 \rvert \le (2 N_0 + 1)\max_{j \in \{1,2,3\}} \Adv(D_j; M) + 2^{-\Omega(M)}$. If $\lvert p_0 - p_5 \rvert \ge M^{-B}$ infinitely often, pigeonholing gives a single $D_j$ with $\Adv(D_j; M) \ge M^{-(B+3)}$ infinitely often (as $2(2 N_0 + 1) \le M^3$ for large $M$), contradicting Proposition~\ref{prop:gen-lwe} (with $d_q = 32M$, $c_3 = 2$).
\end{proof}

Next, we isolate the one-dimensional randomized rounding step (requiring no coprimality between $p$ and $q$; it is reused in Corollary~\ref{cor:disc-lwe}).

\begin{lemma}[1D randomized modulus switching]\label{lem:rand-round}
Let $2 \le p \le q$ be integers and $v \ge 1$ be real. Draw $b \getsr \ZZ_q$ and $k \sim D_{\ZZ, \sqrt{2\pi}\, v, pb/q}$, and set $b' := k \bmod p \in \ZZ_p$ and $g := k/p - b/q$. Let $Q$ draw $a \getsr \ZZ_p$ and then $z \sim D_{\frac{1}{q}\ZZ + \frac{a}{p},\, \sqrt{2\pi}\, v/p}$. Then:
\begin{enumerate}[nosep,label=(\roman*)]
  \item $\TV((b', g), Q) \le 8 e^{-2\pi^2 v^2}$; in particular, $\TV(b', U(\ZZ_p)) \le 8 e^{-2\pi^2 v^2}$.
  \item For $(a, z) \sim Q$, conditioned on $a$, one can couple $pz$ to $W \sim N(0, v^2)$ (independent of $a$) so that $\Pr[\lvert pz - W \rvert > \frac{p}{2q}] = O(p/(qv))$ (with an absolute implied constant).
\end{enumerate}
\end{lemma}
\begin{proof}
Put $r_0 := \sqrt{2\pi}\, v/p$, so $\rho_{\sqrt{2\pi}\, v}(k - pb/q) = \rho_{r_0}(k/p - b/q)$. Writing $k = pt + a$ ($t \in \ZZ$, $a \in \ZZ_p$), as $(t, b)$ ranges over $\ZZ \times \{0, \dots, q-1\}$, $t - b/q = (tq - b)/q$ ranges bijectively over $\frac{1}{q}\ZZ$. Thus each $(a, z)$ with $a \in \ZZ_p$ and $z \in \frac{1}{q}\ZZ + \frac{a}{p}$ comes from a unique $(b, k) \in \ZZ_q \times \ZZ$, giving
\[
  P(a, z) := \Pr[(b', g) = (a, z)] = \frac{\rho_{r_0}(z)}{q\,\rho_{r_0}(\frac{1}{p}\ZZ - \frac{b}{q})},
  \qquad
  Q(a, z) = \frac{\rho_{r_0}(z)}{p\,\rho_{r_0}(\frac{1}{q}\ZZ + \frac{a}{p})}.
\]
Since $qv/p \ge v \ge 1$, rescaling and applying~\eqref{eq:smooth-1d} places $\rho_{r_0}(\frac{1}{p}\ZZ - \frac{b}{q})$ in $p r_0[1 - \delta, 1 + \delta]$ and $\rho_{r_0}(\frac{1}{q}\ZZ + \frac{a}{p})$ in $q r_0[1 - \delta, 1 + \delta]$ for $\delta := \delta(v) = 4 e^{-2\pi^2 v^2} \le 1/4$. Hence $\lvert P(a, z)/Q(a, z) - 1 \rvert \le \frac{2\delta}{1 - \delta} < 4\delta$, so $\TV(P, Q) \le 2\delta = 8 e^{-2\pi^2 v^2}$.

For~(ii), fix $a \in \ZZ_p$ and write $z = \frac{u}{q} + \frac{a}{p}$ ($u \in \ZZ$). Under $Q \mid a$, $u \sim D_{\ZZ, \sqrt{2\pi}\, v_g, -qa/p}$ with $v_g := qv/p \ge 1$. For $W \sim N(0, v^2)$, $\frac{q}{p} W - \frac{qa}{p} \sim N(-qa/p, v_g^2)$, so Lemma~\ref{lem:hs-samplers}(a) couples $u$ to $\tilde{u} := \nint{\frac{q}{p} W - \frac{qa}{p}}$ with $\Pr[u \ne \tilde{u}] = O(1/v_g) = O(p/(qv))$; whenever $u = \tilde{u}$, $\lvert qz - \frac{q}{p} W \rvert \le 1/2$, i.e., $\lvert pz - W \rvert \le \frac{p}{2q}$.
\end{proof}

\begin{lemma}[Modulus switching $q \to p$]\label{lem:mod-switch}
There is a uniform randomized algorithm $\MS$ that, given integers $M \ge 14$, $N \in [N_0, 144 M^2]$, $1 \le m \le m_0$, $2 \le p \le 2^M$, rationals $\sigma' \in [N/p, 1]$ and $\tau^2 \in (0, \frac{1}{128}(\sigma')^2]$, and $(\bB, \bb^\top) \in \ZZ_q^{m_0 \times N_0} \times \ZZ_q^{m_0}$, runs in worst-case time $\poly(M, m_0, \bitlen(\sigma', \tau^2))$ and outputs a pair in $\ZZ_p^{m \times N} \times \ZZ_p^{m}$ satisfying (with absolute implied constants)
\begin{align*}
  \TV\bigl(\MS(\cD_{\mathrm{bin}}(M, m_0, \tau)),\, \cD_{\LWE}(N, m, p, \sigma')\bigr) &= O(m N 2^{-M}), \\
  \TV\bigl(\MS(U(\ZZ_q^{m_0 \times N_0} \times \ZZ_q^{m_0})),\, \cD_U(N, m, p)\bigr) &= O(m N 2^{-M}).
\end{align*}
\end{lemma}
\begin{proof}
Set $V_{\mathrm{rem}} := (\sigma')^2 - \tau^2 - M^2(N_0/2)/p^2 \in \QQ$. Because $M^2(N_0/2) = N_0^2/128$ and $\sigma' \ge N/p \ge N_0/p$, we have $\frac{1}{2} 2^{-2M} \le \frac{1}{2}(\sigma')^2 \le V_{\mathrm{rem}} \le (\sigma')^2 \le 1$. Bisect $[0, 1]$ for $3M + 6$ steps (comparing squared dyadic midpoints with $V_{\mathrm{rem}}$) to obtain a dyadic rational $\sigma'' \in (0, 1]$ with $\lvert \sigma'' - \sqrt{V_{\mathrm{rem}}} \rvert \le 2^{-(3M+6)} \le 2^{-M} V_{\mathrm{rem}} \le 2^{-M}\sqrt{V_{\mathrm{rem}}}$.

Using the first $m$ rows of $(\bB, \bb^\top)$, for each $i \in [m]$ the algorithm $\MS$: (a)~for $j \in [N_0]$, draws $k_{i,j}$ from $D_{\ZZ, \sqrt{2\pi}\, M, p B_{i,j}/q}$ (via Lemma~\ref{lem:hs-samplers}(a), $P = M$) and sets $B'_{i,j} := k_{i,j} \bmod p$; (b)~for $j \in \{N_0 + 1, \dots, N\}$, draws $B'_{i,j} \in \ZZ_p$ (via Lemma~\ref{lem:hs-samplers}(c), $P = M$); and (c)~draws $\hat{g}_i$ via Lemma~\ref{lem:hs-samplers}(b) ($\precL = M^4$) and sets $\tilde{y}_i := \nint{\frac{p b_i}{q} + p\sigma'' \hat{g}_i} \bmod p$. It then draws $\bt \in \ZZ_p^N$ entrywise (Lemma~\ref{lem:hs-samplers}(c), $P = M$) and outputs $(\bB', \tilde{\by}^\top + \bB'\bt^\top \bmod p)$.

\emph{On $\cD_{\mathrm{bin}}(M, m_0, \tau)$.}
Put $g_{i,j} := k_{i,j}/p - B_{i,j}/q$ and $\bar{\bx} := (\bx, 0^{N - N_0}) \in \ZZ_p^N$. Since $b_i \equiv \sum_{j=1}^{N_0} B_{i,j} x_j + \nint{\tilde{e}_i} \pmod q$ and $\frac{p}{q} B_{i,j} = k_{i,j} - p g_{i,j} \equiv B'_{i,j} - p g_{i,j} \pmod p$, we have in $\RR/p\ZZ$:
\begin{equation}\label{eq:ms-row}
  \frac{p b_i}{q} \equiv \langle \bB'_i, \bar{\bx} \rangle - \sum_{j=1}^{N_0} x_j (p g_{i,j}) + \frac{p}{q}\nint{\tilde{e}_i} \pmod p,
\end{equation}
where $\bB'_i$ is the $i$-th row of $\bB'$, so $\tilde{y}_i = \bigl(\langle \bB'_i, \bar{\bx} \rangle + \nint{-\sum_j x_j(p g_{i,j}) + \frac{p}{q}\nint{\tilde{e}_i} + p\sigma'' \hat{g}_i}\bigr) \bmod p$ depends on $(B_{i,j}, k_{i,j})$ only through $(B'_{i,j}, g_{i,j})$. Replacing the approximate draws in~(a), (b), and $\bt$ by ideal ones, and then replacing each $(B'_{i,j}, g_{i,j})$ by $Q$ from Lemma~\ref{lem:rand-round}(i) ($v = M$), costs $O(m N e^{-\Omega(M^2)}) = O(m N 2^{-M})$ in total (with absolute constants), making $\bB'$ and $\bt$ exactly uniform.

By Lemma~\ref{lem:rand-round}(ii) and Lemma~\ref{lem:hs-samplers}(b), couple $(p g_{i,j})$ to i.i.d.\ $W_{i,j} \sim N(0, M^2)$ and $(p\sigma'' \hat{g}_i)$ to i.i.d.\ $Z''_i \sim N(0, (p\sigma'')^2)$, independent of each other and of $(\bB', \bx, \tilde{\be}, \bt)$, so that $\lvert p g_{i,j} - W_{i,j} \rvert \le \frac{p}{2q}$ and $\lvert p\sigma'' \hat{g}_i - Z''_i \rvert \le p\sigma'' 2^{-M^4}$ hold for all $i, j$ except on an event $E_{\mathrm{bad}}$ of probability $O(m N_0 p/(qM) + m 2^{-M^4}) = O(m N 2^{-M})$ (as $p/q \le 2^{-31M}$). Write the argument of $\nint{\cdot}$ in $\tilde{y}_i$ as $G_i + \eta_i$, where
\[
  G_i := -\sum_{j=1}^{N_0} x_j W_{i,j} + \frac{p}{q}\tilde{e}_i + Z''_i;
\]
outside $E_{\mathrm{bad}}$, every $i$ satisfies $\lvert \eta_i \rvert \le \varepsilon_\eta := (N_0 + 1)\frac{p}{2q} + p\sigma'' 2^{-M^4} = O(N 2^{-M})$. Conditioned on $(\bx, \bB')$, since $\sum_{j=1}^{N_0} x_j^2 = N_0/2$, the $G_i$ are i.i.d.\ $N(0, s_G^2)$ with $s_G^2 = p^2((\sigma')^2 + (\sigma'')^2 - V_{\mathrm{rem}})$. Because $\lvert (\sigma'')^2 - V_{\mathrm{rem}} \rvert \le 3 \cdot 2^{-M} V_{\mathrm{rem}} \le 3 \cdot 2^{-M}(\sigma')^2$ and $3 \cdot 2^{-M} < 1/2$ (for $M \ge 3$), we have $s_G^2 \ge \frac{1}{2}(p\sigma')^2 \ge \frac{1}{2} N^2 \ge 1$ and $\lvert \ln(s_G/(p\sigma')) \rvert \le 3 \cdot 2^{-M}$. Outside $E_{\mathrm{bad}}$, $\nint{G_i + \eta_i} \ne \nint{G_i}$ forces $\dist(G_i, \ZZ + 1/2) \le \varepsilon_\eta$, which has probability at most $4\varepsilon_\eta$ (as $G_i \bmod 1$ has density $< 2$). Dropping $\eta_i$ therefore costs $\Pr[E_{\mathrm{bad}}] + 4 m \varepsilon_\eta = O(m N 2^{-M})$, and replacing each $G_i$ by $N(0, (p\sigma')^2)$ costs at most $6 m 2^{-M}$. Adding $\bB'\bt^\top \bmod p$ shifts $\bar{\bx}$ to the independent uniform secret $\bs := \bar{\bx} + \bt \bmod p$, yielding $\cD_{\LWE}(N, m, p, \sigma')$.

\emph{On uniform input.}
Here $\bB'$ and $\tilde{y}_1, \dots, \tilde{y}_{m}$ are mutually independent, and $\TV(\bB', U(\ZZ_p^{m \times N})) = O(m N 2^{-M})$ by Lemma~\ref{lem:hs-samplers}(a),(c) and Lemma~\ref{lem:rand-round}(i). For any fixed $\hat{g}_i$ and $a \in \ZZ_p$, the condition $\frac{p b_i}{q} + p\sigma'' \hat{g}_i + \frac{1}{2} \in [a, a+1) \pmod p$ selects a half-open arc of length $q/p$ in $\RR/q\ZZ$, containing $\lfloor q/p \rfloor$ or $\lceil q/p \rceil$ integers of $\ZZ_q$; hence $\TV(\tilde{y}_i, U(\ZZ_p)) \le p/(2q) \le 2^{-31M}$. Thus $\TV((\bB', \tilde{\by}^\top), \cD_U(N, m, p)) = O(m N 2^{-M})$, and adding $\bB'\bt^\top \bmod p$ preserves $\cD_U(N, m, p)$.
\end{proof}

\begin{proof}[Proof of Theorem~\ref{thm:poly-lwe}]
Suppose a strict-PPT oracle distinguisher $\cD(1^N)$ (outputting in $\{0,1\}$, without loss of generality) has signed advantage $\Delta_N := \Pr[\cD^{\LWE}(1^N) = 1] - \Pr[\cD^{U}(1^N) = 1]$ with $\lvert \Delta_N \rvert \ge N^{-B'}$ for a fixed integer $B' \ge 1$ and infinitely many $N$. Fix an integer $c_D \ge 1$ such that $\cD(1^N)$ runs in time at most $m(N) := N^{c_D}$ for all large $N$, and view $\cD(1^N, \cdot)$ as taking an input in $\ZZ_p^{m(N) \times N} \times \ZZ_p^{m(N)}$.

Partition $\ZZ_{\ge 256}$ into intervals $I_M := [64 M^2, 64(M+1)^2) \cap \ZZ$ ($M \ge 2$), so $\lvert I_M \rvert = 128 M + 64$ and $N_0 \le N \le 144 M^2$ for all $N \in I_M$. Infinitely many $M$ are \emph{good}, meaning some $N \in I_M$ has $\lvert \Delta_N \rvert \ge N^{-B'}$. Set
\[
  m_0 := (144 M^2)^{c_D}, \qquad c_1 := 2 c_D + 1, \qquad c_2 := 2 c_p + c_D + 10, \qquad \sigma := M^{-c_2},
\]
$\beta := 4 M \sqrt{m_0 N_0}\,\sigma = 32 \cdot 12^{c_D} M^{-2 c_p - 8} \in \QQ$ (noting $\sqrt{m_0 N_0} \in \ZZ$), and $\tau := \sqrt{\sigma^2 + \beta^2}$. Since $\sigma'(N) \ge N/p(N) \ge N^{-c_p} = \Omega_{c_p}(M^{-2 c_p})$ uniformly over $N \in I_M$, we may fix a constant $M_0 \ge 14$ such that for all $M \ge M_0$ and $N \in I_M$: $\cD(1^N)$ runs in time $\le m(N) \le m_0 \le M^{c_1}$, $2 \le p(N) \le N^{c_p} \le 2^M$, $N/p(N) \le \sigma'(N) \le 1$, $\beta \le 1$, $\tau^2 \le \frac{1}{128}(\sigma'(N))^2$, and $N^{-B'} \ge M^{-2B' - 1}$.

Define a strict-PPT distinguisher $\cT(1^M, \bB, \bb^\top)$ (outputting $0$ if $M < M_0$):
\begin{enumerate}[nosep,label=\arabic*.]
  \item Independently of $(\bB, \bb^\top)$, for each $N \in I_M$ run $\cD(1^N, \cdot)$ on $T_{\mathrm{est}} := M^{4B' + 10}$ self-generated $\LWE$ batches (noting $p\sigma' \ge N \ge 1$) and $T_{\mathrm{est}}$ uniform batches to compute the empirical difference $\hat{\Delta}_N$. Pick $N^* \in I_M$ maximizing $\lvert \hat{\Delta}_N \rvert$ (ties broken deterministically), and set $\hat{\nu} := +1$ if $\hat{\Delta}_{N^*} \ge 0$ and $-1$ otherwise.
  \item Apply $\MS$ (Lemma~\ref{lem:mod-switch}) to $(\bB, \bb^\top)$ at dimension $N^*$ (with $m(N^*)$, $p(N^*)$, $\sigma'(N^*)$, and $\tau^2$) to get $(\bB', (\bb')^\top)$, compute $o \leftarrow \cD(1^{N^*}, \bB', (\bb')^\top)$, and output $o$ if $\hat{\nu} = +1$, else $1 - o$.
\end{enumerate}
In step~1, all $2\lvert I_M \rvert T_{\mathrm{est}}$ batches lie within statistical distance $2^{-\Omega(M^2)}$ of ideal batches, so Hoeffding's inequality and a union bound over $I_M$ give $\max_{N \in I_M} \lvert \hat{\Delta}_N - \Delta_N \rvert \le \frac{1}{8} M^{-2B'-1}$ except with probability $4\lvert I_M \rvert e^{-M^8/128} + 2^{-\Omega(M^2)} = 2^{-\Omega(M^2)}$. On this event, for any good $M \ge M_0$ we have $\lvert \hat{\Delta}_{N^*} \rvert \ge \frac{7}{8} M^{-2B'-1}$, hence $\lvert \Delta_{N^*} \rvert \ge \frac{3}{4} M^{-2B'-1}$ and $\hat{\nu} = \sgn(\Delta_{N^*})$. Since $\hat{\nu}\Delta_{N^*} \ge -1$ always, $\EE[\hat{\nu}\Delta_{N^*}] \ge \frac{1}{2} M^{-2B'-1}$ for all sufficiently large good $M$.

In step~2, conditioned on $(N^*, \hat{\nu})$, Lemma~\ref{lem:mod-switch} ensures that $\cT$'s signed advantage is at least $\hat{\nu}\Delta_{N^*} - O(m_0 M^2 2^{-M})$. Averaging over $(N^*, \hat{\nu})$ yields, for all sufficiently large good $M$,
\begin{align*}
  \Pr\bigl[\cT(1^M, \cD_{\mathrm{bin}}(M, m_0, \tau)) = 1\bigr]
    &- \Pr\bigl[\cT(1^M, U(\ZZ_q^{m_0 \times N_0} \times \ZZ_q^{m_0})) = 1\bigr] \\
  &\ge \tfrac{1}{2} M^{-2B'-1} - O(m_0 M^2 2^{-M}) \ge M^{-2B'-2},
\end{align*}
contradicting Lemma~\ref{lem:bin-lwe}.
\end{proof}

\subsection{Standard Variants}\label{sec:lwe-variants}

\begin{corollary}[Prime-modulus $\LWE$]\label{cor:prime-lwe}
For every fixed integer $c' \ge 1$, let $p(N)$ be the smallest prime in $[N^{c'+2}, 2 N^{c'+2}]$ (existing by Bertrand's postulate and deterministically computable in $\poly(N)$ time by trial division), and put $\sigma'(N) := N^{-c'}$. For every fixed rational $0 < \kappa < 1$, under $\HS(\kappa)$, unbounded-sample decision $\LWE$ with parameters $(N, p(N), \sigma'(N))$ has no successful strict-PPT oracle distinguisher.
\end{corollary}
\begin{proof}
Apply Theorem~\ref{thm:poly-lwe} with $c_p := c' + 3$: for $N \ge 2$, $p(N) \le 2 N^{c'+2} \le N^{c_p}$ and $N/p(N) \le N^{-c'-1} \le \sigma'(N) \le 1$.
\end{proof}

Theorem~\ref{thm:poly-lwe} gives \emph{rounded}-Gaussian noise (Regev's $\bar{\Psi}_\alpha$ with $\alpha = \sqrt{2\pi}\,\sigma'$~\cite{Reg09}). Because the bound $\TV(D_{\ZZ, \alpha p}, \nint{N(0, (p\sigma')^2)}) = O(1/(p\sigma'))$ from Lemma~\ref{lem:hs-samplers}(a) is only inverse-polynomial when $p\sigma' = \poly(N)$, we obtain discrete-Gaussian noise by replacing the deterministic rounding in step~(c) of $\MS$ with discrete-Gaussian rounding.

\begin{corollary}[Discrete-Gaussian $\LWE$]\label{cor:disc-lwe}
Under the hypotheses of Theorem~\ref{thm:poly-lwe}, the same conclusion holds when $\nint{N(0, (p\sigma')^2)}$ is replaced by $D_{\ZZ, \sqrt{2\pi}\, p\sigma'}$ (including for the prime moduli of Corollary~\ref{cor:prime-lwe}).
\end{corollary}
\begin{proof}
Modify step~1 of Theorem~\ref{thm:poly-lwe} to sample self-generated errors from $D_{\ZZ, \sqrt{2\pi}\, p\sigma'}$, and modify step~(c) of $\MS$ (Lemma~\ref{lem:mod-switch}) to skip the bisection, set $s_1^2 := p^2 V_{\mathrm{rem}} \in \QQ$ (so $s_1 := \sqrt{p^2 V_{\mathrm{rem}}} \ge N/\sqrt{2} \ge 1$), draw $k_i$ from $D_{\ZZ, r_1, p b_i / q}$ ($r_1 := \sqrt{2\pi}\, s_1$, via Lemma~\ref{lem:hs-samplers}(a) with $P = M$), and set $\tilde{y}_i := k_i \bmod p$.

Put $s_0 := \sqrt{M^2(N_0/2) + p^2\tau^2}$, $s := p\sigma' = \sqrt{s_0^2 + s_1^2}$, $r := \sqrt{2\pi}\, s \ge r_1$, $w_x(k) := \rho_{r_1}(k - x)$, and $Z(x) := \rho_{r_1}(\ZZ - x)$. By~\eqref{eq:smooth-1d}, $Z(x) \in r_1[1 - \delta_1, 1 + \delta_1]$ (so $Z(x) \ge \frac{3}{4} r_1 > s_1$) and $\rho_r(\ZZ) \in r[1 - \delta_1, 1 + \delta_1]$ for $\delta_1 := \delta(s_1) \le 4 e^{-\pi^2 N^2} \le 1/4$. Since $g(u) := (u/s_1^2) e^{-u^2/(2s_1^2)}$ is unimodal on $[0, \infty)$ with maximum $(s_1\sqrt{e})^{-1}$ at $u = s_1$ and integral $1$, splitting $k \ge y$ and $k < y$ at distance $s_1$ from $y$ gives $\sum_{k \in \ZZ} g(\lvert k - y \rvert) \le 4/(s_1\sqrt{e}) + 2 < 5$. Integrating $\lvert \partial_x w_x(k) \rvert = g(\lvert k - x \rvert)$ yields $\|w_{x+\eta} - w_x\|_1 \le 5\lvert \eta \rvert$, so for all $x, \eta \in \RR$,
\[
  \TV(D_{\ZZ, r_1, x+\eta},\, D_{\ZZ, r_1, x})
  \le \frac{\|w_{x+\eta} - w_x\|_1 + \lvert Z(x+\eta) - Z(x) \rvert}{2 Z(x)}
  \le \frac{5\lvert \eta \rvert}{s_1}.
\]
On $\cD_{\mathrm{bin}}(M, m_0, \tau)$, passing to ideal draws (including $k_i$), rewriting via~\eqref{eq:ms-row}, and then passing to $Q$ and coupling $(p g_{i,j})$ to $W_{i,j} \sim N(0, M^2)$ as in Lemma~\ref{lem:mod-switch} gives $\tilde{y}_i \sim (\langle \bB'_i, \bar{\bx} \rangle + D_{\ZZ, r_1, G_{0,i} + \eta_i}) \bmod p$ with $G_{0,i} := -\sum_{j=1}^{N_0} x_j W_{i,j} + \frac{p}{q}\tilde{e}_i$, where $\lvert \eta_i \rvert \le \varepsilon_\eta := (N_0 + 1)\frac{p}{2q}$ for all $i$ outside probability $O(m N 2^{-M})$. Truncating $\eta_i$ to $0$ when $\lvert \eta_i \rvert > \varepsilon_\eta$ and applying the center-shift bound removes $\eta_i$ at cost $O(m N 2^{-M}) + 5 m \varepsilon_\eta / s_1 = O(m N 2^{-M})$. Conditioned on $(\bx, \bB')$, the $G_{0,i}$ are i.i.d.\ $N(0, s_0^2)$ (density $\phi_{s_0}$); since $\rho_{r_1}(k - x)/r_1$ is the $N(0, s_1^2)$ density at $k - x$ and $N(0, s_0^2) * N(0, s_1^2) = N(0, s^2)$, every $k \in \ZZ$ satisfies
\[
  \int_{\RR} \phi_{s_0}(x)\,\frac{\rho_{r_1}(k - x)}{Z(x)}\, dx
  \in \left[\frac{1}{1+\delta_1},\, \frac{1}{1-\delta_1}\right] \frac{\rho_r(k)}{r}
  \subseteq \left[\frac{1-\delta_1}{1+\delta_1},\, \frac{1+\delta_1}{1-\delta_1}\right] D_{\ZZ, r}(k),
\]
so each row's error is within statistical distance $\frac{\delta_1}{1-\delta_1} \le 2\delta_1$ of $D_{\ZZ, r} \bmod p$, and adding $\bB'\bt^\top \bmod p$ makes the secret uniform. On uniform input, Lemma~\ref{lem:rand-round}(i) with $v = s_1$ gives $\TV(\tilde{y}_i, U(\ZZ_p)) \le e^{-\Omega(M^2)} + 8 e^{-2\pi^2 s_1^2}$. Thus both $O(m N 2^{-M})$ bounds of Lemma~\ref{lem:mod-switch} remain valid.
\end{proof}

\begin{corollary}[Normal-form $\LWE$ modulo $2^{r_Q}$ via~\cite{ACPS09}]\label{cor:nf-lwe}
Fix an integer $c_Q \ge 3$. For $N \ge 2$, put $r_Q := \lceil c_Q \log N \rceil$, $Q := 2^{r_Q}$, $\sigma' := N^{-(c_Q - 1)}$, and $B_Q := 2 N^2$ (so $Q\sigma' \in [N, 2N)$). Let $\chi := \nint{N(0, (Q\sigma')^2)}$, and let $\bar{\chi}$ sample $\chi$ via Lemma~\ref{lem:hs-samplers}(b) ($\precL = N^4$), replacing outputs of absolute value $> B_Q$ by $0$. Then $\TV(\bar{\chi}, \chi) = 2^{-\Omega(N^2)}$, and for every fixed rational $0 < \kappa < 1$, under $\HS(\kappa)$, no strict-PPT oracle distinguisher $\cD'(1^N)$ has non-negligible advantage in distinguishing $(\ba, \ba\bs^\top + e \bmod Q)$---for a single $\bs \sim \bar{\chi}^N$ (or $\chi^N$) and fresh $\ba \getsr \ZZ_Q^N$, $e \sim \bar{\chi}$ (or $\chi$)---from fresh uniform samples in $\ZZ_Q^N \times \ZZ_Q$.
\end{corollary}
\begin{proof}
Theorem~\ref{thm:poly-lwe} applies with $c_p := c_Q + 1$ (since $N^{c_Q} \le Q < 2 N^{c_Q} \le N^{c_Q+1}$ for $N \ge 2$), and $B_Q/(Q\sigma') > N$ gives $\Pr[\lvert \chi \rvert > B_Q] \le 2 e^{-N^2/2}$, hence $\TV(\bar{\chi}, \chi) = 2^{-\Omega(N^2)}$.

Given $\cD'(1^N)$ against the $\chi$-oracle, $\cD(1^N)$ draws up to $N$ blocks of $N$ oracle samples $(\bA_1, \bb_1^\top) \in \ZZ_Q^{N \times N} \times \ZZ_Q^N$, stopping at the first block with $\bA_1 \bmod 2$ invertible over $\FF_2$ (else outputting $0$). Starting from $\bX := (\bA_1 \bmod 2)^{-1} \in \{0,1\}^{N \times N}$, $\lceil \log r_Q \rceil$ Hensel-lifting steps $\bX \leftarrow \bX(2\bI_N - \bA_1\bX) \bmod Q$ yield $\bA_1^{-1} \bmod Q$ (as $\bI_N - \bA_1\bX(2\bI_N - \bA_1\bX) = (\bI_N - \bA_1\bX)^2$). $\cD$ answers each query of $\cD'$ by fetching a fresh $(\ba, b)$ and returning $(\ba', b') := (-\ba\bA_1^{-1},\, b - \ba\bA_1^{-1}\bb_1^\top) \bmod Q$. Each block is invertible mod $2$ with probability $\prod_{j=1}^N (1 - 2^{-j}) \ge \frac{1}{2}(1 - \sum_{j=2}^N 2^{-j}) > \frac{1}{4}$, so $\cD$ avoids aborting with probability $p_{\mathrm{ok}} \ge 1 - (3/4)^N$ (depending only on the $\bA$-matrices). Conditioned on not aborting, $\bb_1^\top \equiv \bA_1\bs^\top + \be_1^\top \pmod Q$ gives $b' \equiv \ba'\be_1^\top + e \pmod Q$ with $\be_1 \sim \chi^N$ and fresh uniform $\ba'$, while uniform $(\ba, b)$ maps bijectively to uniform $(\ba', b')$; thus $\cD$ achieves $p_{\mathrm{ok}}$ times $\cD'$'s advantage. Switching between $\chi$ and $\bar{\chi}$ over $T(N) = \poly(N)$ queries shifts the $\LWE$ view by at most $(N + T(N))\TV(\bar{\chi}, \chi) = 2^{-\Omega(N^2)}$. (The same argument works for prime moduli, and for discrete-Gaussian errors modulo $2^{r_Q}$ or prime~$p$, via Corollaries~\ref{cor:prime-lwe}--\ref{cor:disc-lwe}.)
\end{proof}

\section{Applications}\label{sec:poly-lit}
Here, we observe some consequences of the results of the previous section.
Throughout this section, for $N \ge 2$ we fix Corollary~\ref{cor:nf-lwe} at $c_Q := 10$:
\[
  r_Q := \lceil 10 \log N \rceil, \qquad Q := 2^{r_Q} \in [N^{10}, 2 N^{10}), \qquad \sigma' := N^{-9}, \qquad B_Q := 2 N^2,
\]
with $\chi$ and its $B_Q$-bounded sampler $\bar{\chi}$ ($\TV(\bar{\chi}, \chi) = 2^{-\Omega(N^2)}$). 

\subsection{Compact Leveled Fully Homomorphic Encryption}\label{sec:fhe}

\begin{corollary}[Compact leveled FHE via~\cite{GSW13,BV14,AP14}]\label{cor:fhe}
Fix a rational $0 < \kappa < 1$. Under $\HS(\kappa)$, there is a strict-PPT leveled public-key FHE scheme $(\KeyGen, \Enc, \mathrm{Eval}, \Dec)$ for single-output fan-in-$2$ NAND circuits:
\begin{enumerate}[nosep,label=(\roman*)]
  \item \emph{Compactness:} On $(1^N, 1^L)$ ($N \ge 2$, $L \ge 0$), $\KeyGen$ outputs $(\pk, \mathrm{evk}, \sk)$ of bit lengths $\tilde{O}(N^2)$, $\tilde{O}(L N^3)$, and $\tilde{O}(N)$. For any circuit $C$ of depth $\le L$ on $n_{\mathrm{in}}$ inputs, $\mathrm{Eval}$ runs in time $\poly(N, L, \lvert C \rvert)$ ($\lvert C \rvert$ counting input and constant wires) and outputs an $O(N \log N)$-bit ciphertext, independent of $L$ and $\lvert C \rvert$.
  \item \emph{Perfect correctness:} For all sufficiently large $N$, every $L \ge 0$, every such $C$, every $\bx \in \{0,1\}^{n_{\mathrm{in}}}$, and all coins, $\Dec(\sk, \mathrm{Eval}(\mathrm{evk}, C, \Enc(\pk, x_1), \dots, \Enc(\pk, x_{n_{\mathrm{in}}}))) = C(\bx)$.
  \item \emph{CPA security and pseudorandom keys:} For every strict-PPT $\cA(1^N)$ that first outputs $1^L$, $(\pk, \mathrm{evk})$ is computationally indistinguishable from a uniform bit string, and given $(\pk, \mathrm{evk})$ and $\Enc(\pk, i^*)$ ($i^* \getsr \{0,1\}$), $\cA$'s guess $i'$ satisfies that $\lvert \Pr[i' = i^*] - 1/2 \rvert$ is negligible in $N$.
\end{enumerate}
\end{corollary}
\begin{proof}[Proof sketch]
We combine GSW encryption~\cite{GSW13} with CRT-free sequential bootstrapping~\cite{BV14,AP14} along a chain of $L + 1$ independent keys. Put $m_Q := (N+1) r_Q$, $m_{\pk} := m_Q + 2N$, $r_0 := \lceil \log(64 N^3) \rceil$, and $q_0 := 2^{r_0} \in [64 N^3, 128 N^3)$; note $2 q_0 \mid Q$ for all $N \ge 2$ ($2 q_0 = 1024 = Q$ at $N = 2$, and $2 q_0 < 256 N^3 < N^{10} \le Q$ for $N \ge 3$). Set $\bG := \bI_{N+1} \otimes (1, 2, \dots, Q/2) \in \ZZ_Q^{(N+1) \times m_Q}$, and let $\bG^{-1}(\bX)$ be the binary decomposition of $\bX$ (entries in $\{0,1\}$, $\bG\bG^{-1}(\bX) \equiv \bX \pmod Q$). For $\bs \in \ZZ^N$, put $\bt_{\bs} := (-\bs, 1)$. A GSW ciphertext of $\mu \in \{0,1\}$ under $\bs$ with noise bound $B$ is $\bC \in \ZZ_Q^{(N+1) \times m_Q}$ satisfying $\bt_{\bs}\bC \equiv \mu \bt_{\bs}\bG + \be \pmod Q$ with $\|\be\|_\infty \le B$. Secret-key GSW encryption outputs $\bigl(\begin{smallmatrix} \bA \\ \bs\bA + \be \end{smallmatrix}\bigr) + \mu\bG \bmod Q$ for $\bA \getsr \ZZ_Q^{N \times m_Q}$, $\be \sim \bar{\chi}^{m_Q}$ (noise $\le B_Q$).

$\KeyGen(1^N, 1^L)$ draws $\bs^{(0)}, \dots, \bs^{(L)} \sim \bar{\chi}^N$ (so $\|\bs^{(\ell)}\|_1 \le 2 N^3$), sets $\sk := \bs^{(L)}$ and $\pk := \bigl(\begin{smallmatrix} \bA_{\pk} \\ \bs^{(0)}\bA_{\pk} + \be_{\pk} \end{smallmatrix}\bigr) \bmod Q$ ($\bA_{\pk} \getsr \ZZ_Q^{N \times m_{\pk}}$, $\be_{\pk} \sim \bar{\chi}^{m_{\pk}}$), and for $0 \le \ell < L$ lets $\mathrm{evk}_\ell := (\bK_{i,j}^{(\ell)})_{i \in [N],\, 0 \le j < r_0}$ hold secret-key GSW encryptions under $\bs^{(\ell+1)}$ of the bits $s_{i,j}^{(\ell)}$ of $s_i^{(\ell)} \bmod q_0$. $\Enc(\pk, \mu)$ draws $\bR \getsr \{0,1\}^{m_{\pk} \times m_Q}$ and outputs $\pk\cdot\bR + \mu\bG \bmod Q$ (noise $\le B_{\mathrm{fresh}} := m_{\pk} B_Q$). Homomorphic NAND maps $\bC_1, \bC_2$ (noise $\le B$) to $\bG - \bC_1\bG^{-1}(\bC_2) \bmod Q$, encrypting $1 - \mu_1\mu_2$ with noise $\le (m_Q + 1) B$.

To bootstrap a level-$\ell$ ciphertext $\bC$ of $\mu$ (noise $< Q/16$) to level $\ell + 1$, take its last column $(\ba, b)^\top$ (so $b - \ba(\bs^{(\ell)})^\top \equiv \mu Q/2 + e \pmod Q$, $\lvert e \rvert < Q/16$) and put $\tilde{\ba} := \rnd_{q_0}(\ba)$, $\tilde{b} := \rnd_{q_0}(b)$. By Lemma~\ref{lem:rounding}(i) and $\|\bs^{(\ell)}\|_1 \le 2 N^3$, dividing the congruence modulo $Q$ by $Q/q_0$ gives $\tilde{b} - \sum_{i=1}^N \tilde{a}_i s_i^{(\ell)} \equiv \mu q_0/2 + \tilde{e} \pmod{q_0}$ with $\lvert \tilde{e} \rvert \le \frac{q_0}{Q}\lvert e \rvert + \frac{1}{2}(1 + 2 N^3) < \frac{q_0}{16} + \frac{q_0}{32} < \frac{q_0}{4}$, so $u^* := (\tilde{b} - \sum_i \tilde{a}_i s_i^{(\ell)}) \bmod q_0$ lies in $[q_0/4, 3q_0/4)$ iff $\mu = 1$. Initialize $\bV[\tilde{b}] := \bG$ and $\bV[u] := \bzero$ for $u \in \ZZ_{q_0} \setminus \{\tilde{b}\}$. For each $(i, j)$ with $\Delta := \tilde{a}_i 2^j \bmod q_0$, update in parallel:
\[
  \bV'[u] := \bV[u] + \bK_{i,j}^{(\ell)}\, \bG^{-1}\bigl(\bV[(u + \Delta) \bmod q_0] - \bV[u] \bmod Q\bigr) \bmod Q.
\]
Writing $x_u, \be_u$ for the plaintext and error of $\bV[u]$ (indices mod $q_0$) and $\be_K$ for the error of $\bK_{i,j}^{(\ell)}$, for $\beta = s_{i,j}^{(\ell)} \in \{0,1\}$ the matrix $\bV'[u]$ encrypts $(1 - \beta) x_u + \beta x_{u+\Delta}$ (shifting the unique $1$ by $-\beta\Delta \bmod q_0$) with error $(1 - \beta)\be_u + \beta\be_{u+\Delta} + \be_K \bG^{-1}(\cdots)$, adding at most $m_Q B_Q$ to the $\ell_\infty$ noise. After all $N r_0$ steps, $\sum_{u = q_0/4}^{3q_0/4 - 1} \bV[u] \bmod Q$ is a level-$(\ell+1)$ GSW ciphertext of $\mu$ with noise at most
\[
  B_{\mathrm{boot}} := \frac{q_0}{2} N r_0 m_Q B_Q = O(N^7 \log^2 N),
  \qquad
  B_{\mathrm{nand}} := (m_Q + 1) B_{\mathrm{boot}} = O(N^8 \log^3 N).
\]
For all large $N$, $B_{\mathrm{fresh}} \le B_{\mathrm{boot}}$ and $B_{\mathrm{nand}} < Q/16$. $\mathrm{Eval}$ places inputs and constants ($\bzero, \bG$) at level $0$, evaluates each NAND gate at its depth layer and bootstraps (also refreshing wires that skip layers, caching at most $L\lvert C \rvert$ refreshes, to bring the output to level $L$), and outputs the last column $(\ba, b)^\top \in \ZZ_Q^{N+1}$ ($m_Q$ bits). $\Dec(\bs^{(L)}, (\ba, b)^\top)$ outputs $1$ iff $(b - \ba(\bs^{(L)})^\top) \bmod Q \in [Q/4, 3Q/4)$ (the XOR of its top two bits).

For security, let $\cA(1^N)$ run in time $\le L_{\max} := N^{c_A}$ for large $N$ (so $L \le L_{\max}$). Calling $\pk$ level $0$ and $\mathrm{evk}_{\ell-1}$ level $\ell$, let $H_j$ ($0 \le j \le L_{\max} + 1$) keep levels $\ell < j$ honest and make levels $\ell \ge j$ uniform (among $\ell \le L$). Picking $j^* \in \{0, \dots, L_{\max}\}$ and, when $j^* \le L$, embedding the $\bar{\chi}$-oracle of Corollary~\ref{cor:nf-lwe} at level $j^*$ (as levels $> j^*$ are already uniform in $H_{j^*}$ and $H_{j^*+1}$, and $\bs^{(j^*)}$ is unused in levels $< j^*$; for $j^* > L$, $H_{j^*+1} = H_{j^*}$) shows $(\pk, \mathrm{evk})$ is pseudorandom. In $H_0$, applying~\eqref{eq:lhl} to each column of $\pk\cdot\bR \bmod Q$ gives $\TV((\pk, \Enc(\pk, \mu)), (\pk, U(\ZZ_Q^{(N+1) \times m_Q}))) \le \frac{1}{2} m_Q 2^{-N}$, bounding $\cA$'s advantage by $\frac{1}{2} m_Q 2^{-N}$.
\end{proof}

\subsection{Identity-Based Encryption}\label{sec:ibe}

We first record a strict-PPT version of the binary gadget trapdoor~\cite{MP12} and Klein/GPV preimage sampler~\cite{GPV08} over $\ZZ_Q$.

\begin{lemma}[Gadget trapdoor and preimage sampling; cf.~\cite{MP12,GPV08}]\label{lem:trapdoor}
For $N \ge 2$, set $w := N r_Q$, $\bar{m}_A := w + 2N$, $m_A := \bar{m}_A + w$, $v_x := N \lceil m_A^{3/2} \rceil$, $s := \sqrt{2\pi}\, v_x$, and $\delta := 4 e^{-2\pi^2 N^2}$. Write $L(\bA) := \{\bx \in \ZZ^{m_A} : \bx\bA \equiv \bzero \pmod Q\}$. There are strict-PPT algorithms $(\mathrm{TrapGen}, \mathrm{SamplePre})$ such that: (i)~$\mathrm{TrapGen}(1^N)$ outputs $(\bA, \mathrm{td})$ with $\bA \in \ZZ_Q^{m_A \times N}$ and $\TV(\bA, U(\ZZ_Q^{m_A \times N})) \le \frac{1}{2} w 2^{-N}$; and (ii)~for every $(\bA, \mathrm{td})$ in its support and every $\bt \in \ZZ_Q^N$, one can deterministically compute from $(\mathrm{td}, \bt)$ in $\poly(N)$ time a vector $\bx' \in \ZZ^{m_A}$ with $\bx'\bA \equiv \bt \pmod Q$ and $\|\bx'\|_\infty \le w$, satisfying $\rho_s(L(\bA) + \bx') \in \frac{s^{m_A}}{Q^N}[(1-\delta)^{m_A}, (1+\delta)^{m_A}]$, while $\mathrm{SamplePre}(\mathrm{td}, \bt)$ always outputs in $L(\bA) + \bx'$ within statistical distance $2^{-\Omega(N^2)}$ of $D_{L(\bA) + \bx', s}$ (uniformly in $\bA, \mathrm{td}, \bt$).
\end{lemma}
\begin{proof}
Put $\bG_0 := \bI_N \otimes (1, 2, \dots, Q/2) \in \ZZ_Q^{N \times w}$. $\mathrm{TrapGen}(1^N)$ draws $\bar{\bA} \getsr \ZZ_Q^{\bar{m}_A \times N}$ and $\bR \getsr \{0,1\}^{\bar{m}_A \times w}$, and sets $\bA := \bigl(\begin{smallmatrix} \bar{\bA} \\ \bG_0^\top - \bR^\top \bar{\bA} \end{smallmatrix}\bigr) \bmod Q$; applying~\eqref{eq:lhl} to each row of $\bR^\top \bar{\bA}$ gives~(i). Since $(\bR^\top, \bI_w)\bA \equiv \bG_0^\top \pmod Q$, taking $\bw_t \in \{0,1\}^w$ with $\bw_t \bG_0^\top \equiv \bt \pmod Q$ gives $\bx' := (\bw_t \bR^\top, \bw_t)$ with $\bx'\bA \equiv \bt \pmod Q$ and $\|\bx'\|_\infty \le w$; in particular, $\det(L(\bA)) = Q^N$. Let $\bS_g := \bI_N \otimes \bS_0 \in \ZZ^{w \times w}$ where $\bS_0 \in \ZZ^{r_Q \times r_Q}$ is upper bidiagonal with $2$'s on the diagonal and $-1$'s on the superdiagonal (so $\bS_g \bG_0^\top \equiv \bzero \pmod Q$, $\det(\bS_g) = Q^N$), and let $\bW \in \{0,1\}^{\bar{m}_A \times w}$ satisfy $\bW\bG_0^\top \equiv -\bar{\bA} \pmod Q$. Put
\[
  \bB := \begin{pmatrix} \bI_{\bar{m}_A} & \bW \\ \bzero & \bS_g \end{pmatrix}
         \begin{pmatrix} \bI_{\bar{m}_A} & \bzero \\ \bR^\top & \bI_w \end{pmatrix}
       = \begin{pmatrix} \bI_{\bar{m}_A} + \bW\bR^\top & \bW \\ \bS_g\bR^\top & \bS_g \end{pmatrix} \in \ZZ^{m_A \times m_A},
\]
and $\mathrm{td} := (\bR, \bB)$. Since $\bB\bA \equiv \bzero \pmod Q$ and $\det(\bB) = Q^N$, the rows $\bb_1, \dots, \bb_{m_A}$ of $\bB$ form a basis of $L(\bA)$. Because $w + 1 \le m_A/2$ and $\bS_g\bR^\top$ has entries in $\{-1, 0, 1, 2\}$, every row has squared norm $\le \max\{\bar{m}_A(w+1)^2 + w,\, 4\bar{m}_A + 5\} \le m_A^3$, so its Gram--Schmidt vectors $\tilde{\bb}_j$ satisfy $\tilde{l}_j := \|\tilde{\bb}_j\|_2 \le m_A^{3/2}$ and $v_j := v_x / \tilde{l}_j \ge N$.

$\mathrm{SamplePre}(\mathrm{td}, \bt)$ computes $\bx'$, draws $z_j \in \ZZ$ for $j = m_A, \dots, 1$ via Lemma~\ref{lem:hs-samplers}(a) ($P = N$) at center $c_j := -\langle \bx' + \sum_{i > j} z_i \bb_i, \tilde{\bb}_j \rangle / \tilde{l}_j^2$ and variance $v_j^2$, and outputs $\bx' + \sum_j z_j \bb_j$. The leading principal minors $D_j = \prod_{i=1}^j \tilde{l}_i^2$ of $\bB\bB^\top$ (with $D_0 := 1$) lie in $[1, m_A^{3 m_A}]$ and satisfy $D_j c_j \in \ZZ$ (by Cramer's rule, $D_{j-1}\tilde{\bb}_j \in \ZZ^{m_A}$); combined with $\lvert z_j - c_j \rvert \le 2(N+2)v_j + 1$, we get $1 + \max_{i \ge j}\lvert z_i \rvert \le 2^{O(m_A \log m_A)}(1 + \max_{i > j}\lvert z_i \rvert)$ at each step, keeping all bit lengths $\poly(N)$. With ideal scalar draws (cost $m_A e^{-\Omega(N^2)}$), $\Pr[\bz] = \rho_s(\bx' + \bz\bB) / \prod_{j=1}^{m_A} \rho_{\sqrt{2\pi}\, v_j}(\ZZ - c_j)$. By~\eqref{eq:smooth-1d} and $\prod_j \tilde{l}_j = Q^N$, the denominator lies in $\frac{s^{m_A}}{Q^N}[(1-\delta)^{m_A}, (1+\delta)^{m_A}]$ for all $\bz$; since $\sum_{\bz} \Pr[\bz] = 1$, this yields both the bound on $\rho_s(L(\bA) + \bx')$ and $\TV = O(m_A \delta) = 2^{-\Omega(N^2)}$ from $D_{L(\bA) + \bx', s}$.
\end{proof}

\begin{corollary}[Adaptively secure anonymous IBE via~\cite{CHKP10,MP12,GPV08,BR09}]\label{cor:ibe}
Fix a rational $0 < \kappa < 1$. Under $\HS(\kappa)$, there is a strict-PPT single-bit IBE scheme $(\mathrm{Setup}, \mathrm{Extract}, \Enc, \Dec)$ with identity space $\mathcal{I}_N := \{0,1\}^{< 2^{N r_Q}}$ (containing all $\poly(N)$-length identities for large $N$) such that:
\begin{enumerate}[nosep,label=(\roman*)]
  \item \emph{Perfect correctness:} For all sufficiently large $N$, every $\mathrm{id} \in \mathcal{I}_N$, every $\mu \in \{0,1\}$, and all coins, $\Dec(\mathrm{Extract}(\mathrm{msk}, \mathrm{id}), \Enc(\mathrm{mpk}, \mathrm{id}, \mu)) = \mu$ for $(\mathrm{mpk}, \mathrm{msk}) \leftarrow \mathrm{Setup}(1^N)$.
  \item \emph{ANON-IND-ID-CPA security:} Draw $i^* \getsr \{0,1\}$ and give $\mathrm{mpk}$ to $\cA(1^N)$, with adaptive access to $\mathrm{Extract}(\mathrm{msk}, \cdot)$ on $\mathcal{I}_N$ (returning $\bot$ outside $\mathcal{I}_N$). $\cA$ submits $(\mathrm{id}_0^*, \mathrm{id}_1^*, \mu_0, \mu_1) \in \mathcal{I}_N^2 \times \{0,1\}^2$ with neither identity previously queried (else halt with $b' \getsr \{0,1\}$), receives $\ct^* \leftarrow \Enc(\mathrm{mpk}, \mathrm{id}_{i^*}^*, \mu_{i^*})$, continues querying $\mathrm{Extract}$ (returning $\bot$ on $\{\mathrm{id}_0^*, \mathrm{id}_1^*\}$), and outputs $b' \in \{0,1\}$. For every strict-PPT $\cA$, $\lvert \Pr[b' = i^*] - 1/2 \rvert$ is negligible in $N$.
\end{enumerate}
(Setting $\mathrm{id}_0^* = \mathrm{id}_1^*$ gives adaptive IND-ID-CPA; using $\mulen$ independent vectors $\bu$ below extends to $\mulen(N)$-bit messages for any fixed polynomial $\mulen$.)
\end{corollary}
\begin{proof}[Proof sketch]
We instantiate~\cite{CHKP10} with Lemma~\ref{lem:trapdoor} (keeping $w, m_A, v_x, s, \delta$ and setting $\ell := w = N r_Q$), avoiding an artificial abort as in~\cite{BR09}.

\emph{Hashing and encoding.}
For $\bA_{\mathrm{cr}} \in \ZZ_Q^{2\ell \times N}$, let $h_{\bA_{\mathrm{cr}}} : \mathcal{I}_N \to \{0,1\}^\ell$ be the Merkle--Damg\aa rd extension of the Ajtai hash $H_{\bA_{\mathrm{cr}}} : \{0,1\}^{2\ell} \to \{0,1\}^\ell$; since $2\ell \le Q/8$ (all $N \ge 2$) and $2\ell(\sigma')^2 = O(N^{-17}\log N)$, $\{h_{\bA_{\mathrm{cr}}}\}$ is collision-resistant by Lemma~\ref{lem:crhf} and Theorem~\ref{thm:poly-lwe}. Define a deterministic binary code $C : \{0,1\}^\ell \to \{0,1\}^L$ by concatenating Reed--Solomon and Hadamard codes: put $s_c := \lceil \log(2\ell) \rceil$, $Q_c := 2^{s_c} \in [2\ell, 4\ell)$, $u_c := \lceil \ell/s_c \rceil$, and $n_c := 2 u_c \le Q_c$; build $\FF_{Q_c}$ in deterministic $\poly(\ell)$ time by exhaustive search for an irreducible polynomial of degree $s_c$; evaluate the polynomial of degree $< u_c$ encoding $z \in \{0,1\}^\ell$ at $n_c$ distinct points of $\FF_{Q_c}$; and map each symbol $y \in \FF_2^{s_c}$ to $(\langle y, y' \rangle \bmod 2)_{y' \in \FF_2^{s_c}}$. Then $L := n_c Q_c = O(\ell^2/\log\ell) = O(N^2 \log N)$, and distinct codewords differ in at least $(u_c + 1) Q_c / 2 > L/4$ bits.

\emph{Scheme and correctness.}
$\mathrm{Setup}(1^N)$ runs $(\bA_0, \mathrm{td}_0) \leftarrow \mathrm{TrapGen}(1^N)$, draws uniform $\bA_{\mathrm{cr}} \getsr \ZZ_Q^{2\ell \times N}$, $\bA_{i,0}, \bA_{i,1} \getsr \ZZ_Q^{m_A \times N}$ ($i \in [L]$), and $\bu \getsr \ZZ_Q^N$, and outputs $\mathrm{mpk} := (\bA_{\mathrm{cr}}, \bA_0, (\bA_{i,0}, \bA_{i,1})_{i=1}^L, \bu)$ and $\mathrm{msk} := (\mathrm{mpk}, \mathrm{td}_0)$. For $\gamma := C(h_{\bA_{\mathrm{cr}}}(\mathrm{id}))$, let $\bF_{\mathrm{id}} \in \ZZ_Q^{(L+1) m_A \times N}$ stack $\bA_0, \bA_{1,\gamma_1}, \dots, \bA_{L,\gamma_L}$ vertically, and put $S_{\mathrm{id}} := \{\bx \in \ZZ^{(L+1) m_A} : \bx\bF_{\mathrm{id}} \equiv \bu \pmod Q\}$.
\begin{itemize}[nosep]
  \item $\mathrm{Extract}(\mathrm{msk}, \mathrm{id})$ draws $\bx_1, \dots, \bx_L \sim D_{\ZZ^{m_A}, s}$, computes $\bt := \bu - \sum_{i=1}^L \bx_i \bA_{i,\gamma_i} \bmod Q$ and $\bx_0 \leftarrow \mathrm{SamplePre}(\mathrm{td}_0, \bt)$, and outputs $\bx_{\mathrm{id}} := (\bx_0, \bx_1, \dots, \bx_L)$---falling back, if $\|\bx_{\mathrm{id}}\|_\infty > N v_x$, to $(\bx_0^*, \bzero, \dots, \bzero)$ for the deterministic preimage $\bx_0^*$ of $\bu$ from Lemma~\ref{lem:trapdoor}(ii) ($\|\bx_0^*\|_\infty \le w < N v_x$).
  \item $\Enc(\mathrm{mpk}, \mathrm{id}, \mu)$ draws $\bs \getsr \ZZ_Q^N$, $e_{\msg} \sim \bar{\chi}$, $\be \sim \bar{\chi}^{(L+1) m_A}$, and outputs $(c_{\msg}, \bc^\top) := (\bu\bs^\top + e_{\msg} + \mu Q/2,\, \bF_{\mathrm{id}}\bs^\top + \be^\top) \bmod Q$.
  \item $\Dec(\bx_{\mathrm{id}}, (c_{\msg}, \bc^\top))$ outputs $1$ iff $(c_{\msg} - \bx_{\mathrm{id}}\bc^\top) \bmod Q \in [Q/4, 3Q/4)$.
\end{itemize}
Correctness~(i) holds because $\lvert e_{\msg} - \bx_{\mathrm{id}}\be^\top \rvert \le B_Q + (L+1) m_A B_Q (N v_x) = O(N^{8.5}\log^{3.5} N) < Q/4$ for all large $N$. By Lemma~\ref{lem:trapdoor}(ii)'s uniform coset-mass bound, before the fallback $\bx_{\mathrm{id}}$ is within $\TV = 2^{-\Omega(N^2)}$ of $D_{S_{\mathrm{id}}, s}$---and likewise if a trapdoor on any single block $\bA_{r^*,\gamma_{r^*}}$ is used while sampling the other $L$ blocks from $D_{\ZZ^{m_A}, s}$. Moreover,~\eqref{eq:smooth-1d} gives $\rho_s(S_{\mathrm{id}}) \ge Q^{-N}((1-\delta)/(1+\delta))^{m_A} \rho_s(\ZZ^{(L+1) m_A}) \ge \frac{1}{2} Q^{-N} \rho_s(\ZZ^{(L+1) m_A})$ for $N \ge 2$, and $\EE_{X \sim D_{\ZZ, s}}[e^{\lambda X}] \le e^{v_x^2\lambda^2/2}$ (by~\eqref{eq:poisson-1d}) gives $\Pr[\lvert X \rvert > N v_x] \le 2 e^{-N^2/2}$; thus the fallback fires with probability at most $4(L+1) m_A Q^N e^{-N^2/2} + 2^{-\Omega(N^2)} = 2^{-\Omega(N^2)}$ (as $Q^N = 2^{O(N\log N)}$).

\emph{Security.}
Suppose $\cA(1^N)$ runs in time $\le Q_{\mathrm{id}} := N^{c_A}$ (for large $N$) and achieves $\lvert \Pr[b' = i^*] - 1/2 \rvert \ge N^{-B'}$ infinitely often, for fixed integers $c_A, B' \ge 1$. Let $H_0$ be the real game outputting $o := \mathbf{1}[b' = i^*]$, and let $H_0'$ halt with $o \getsr \{0,1\}$ if any two distinct valid identities among the extraction queries and (when valid) $\{\mathrm{id}_0^*, \mathrm{id}_1^*\}$ collide under $h_{\bA_{\mathrm{cr}}}$. By collision resistance of $h_{\bA_{\mathrm{cr}}}$, $\lvert \Pr_{H_0'}[o = 1] - 1/2 \rvert \ge \frac{1}{2} N^{-B'}$ for infinitely many (\emph{good}) $N$.

Let $t \ge 1$ be least with $4^t \ge 8 Q_{\mathrm{id}} N^{B'} \cdot 3^t$ (so $t = O_{c_A, B'}(\log N) \le L$ for large $N$; output $0$ if $t > L$). Since $(4/3)^3 > 2$, $2^{-t} > \frac{1}{2}(8 Q_{\mathrm{id}} N^{B'})^{-3} = \Omega(N^{-3(c_A + B')})$. In $H_1$, independently sample a $t$-subset $I \subseteq [L]$ and $(k_i)_{i \in I} \getsr \{0,1\}^t$, set $K := (I, (k_i)_{i \in I})$, put $F_K(z) := 0$ if $C(z)_i = k_i$ for all $i \in I$ and $F_K(z) := 1$ otherwise, and halt $H_0'$ with $o \getsr \{0,1\}$ if any valid extraction query $\mathrm{id}_j$ (i.e., not answered with~$\bot$) has $F_K(h_{\bA_{\mathrm{cr}}}(\mathrm{id}_j)) = 0$ or a valid challenge has $F_K(h_{\bA_{\mathrm{cr}}}(\mathrm{id}_{i^*}^*)) = 1$. For any $z^*$ and any $Z = (z_1, \dots, z_{Q'})$ ($Q' \le Q_{\mathrm{id}}$, $z_j \ne z^*$), under exact uniform $K$ we have $\Pr[F_K(z^*) = 0] = 2^{-t}$ and $\Pr[F_K(z_j) = 0 \mid F_K(z^*) = 0] \le (3/4)^t \le (8 Q_{\mathrm{id}} N^{B'})^{-1}$, so the non-abort probability $\eta(z^*, Z)$ lies in $[2^{-t}(1 - \frac{1}{8} N^{-B'}),\, 2^{-t}]$. Coupling $H_1$ with $H_0'$---with $E_{\mathrm{ok}}$ the event of a valid challenge and no collision, $z^* := h_{\bA_{\mathrm{cr}}}(\mathrm{id}_{i^*}^*)$, $Z$ the valid query hashes, and $W$ the output of $H_0'$---gives, for exact uniform $K$ (cf.~\cite{BR09}),
\begin{equation}\label{eq:br-abort}
  \Pr_{H_1}[o = 1] - \tfrac{1}{2}
  = 2^{-t}\EE\bigl[W - \tfrac{1}{2}\bigr]
    - \EE\bigl[\mathbf{1}[E_{\mathrm{ok}}]\bigl(2^{-t} - \eta(z^*, Z)\bigr)\bigl(W - \tfrac{1}{2}\bigr)\bigr],
\end{equation}
so on every large good $N$, $\lvert \Pr_{H_1}[o = 1] - \frac{1}{2} \rvert \ge (\frac{1}{2} - \frac{1}{16}) N^{-B'} 2^{-t} - 2^{-\Omega(N^2)} = \frac{7}{16} N^{-B'} 2^{-t} - 2^{-\Omega(N^2)}$.

Now transition through: ($H_2$) generate $\bA_{i, 1-k_i}$ via $\mathrm{TrapGen}(1^N)$ for $i \in I$ ($\TV \le \frac{1}{2} t w 2^{-N}$); ($H_3$) answer each non-aborting extraction query (without fallback) using the trapdoor of $\bA_{r^*, 1-k_{r^*}}$ for the least $r^* \in I$ with $\gamma_{r^*} = 1 - k_{r^*}$ ($\TV \le Q_{\mathrm{id}} 2^{-\Omega(N^2)}$); ($H_4$) replace $\bA_0$ by uniform ($\TV \le \frac{1}{2} w 2^{-N}$); and ($H_5$) replace $\ct^*$ by uniform in $\ZZ_Q \times \ZZ_Q^{(L+1) m_A}$. A distinguisher against Theorem~\ref{thm:poly-lwe} interpolates between $H_4$ (with $\chi$ in place of $\bar{\chi}$) and $H_5$ using $(2L + 1 - t) m_A + 1$ queries: it fills $\bA_0$, $\bu$, and all $\bA_{i,b}$ with $(i, b) \notin \{(i, 1-k_i) : i \in I\}$ from the oracle's first components, and on a non-aborting challenge ($\gamma^*_i = k_i$ for all $i \in I$) forms $\ct^*$ from the corresponding second components, adding $\mu_{i^*} Q/2 \bmod Q$ to $c_{\msg}$. Reversing $H_4 \to H_1$ inside $H_5$ (keeping $\ct^*$ uniform, cost $2^{-\Omega(N)}$) yields $H_1$ with uniform $\ct^*$; in the coupled game $H_0'$ with uniform $\ct^*$, $i^*$ is independent of $\cA$'s view and $E_{\mathrm{ok}}$ (so $\EE[W - \frac{1}{2}] = 0$), whence~\eqref{eq:br-abort} gives $\lvert \Pr_{H_5}[o = 1] - \frac{1}{2} \rvert \le \frac{1}{16} N^{-B'} 2^{-t} + 2^{-\Omega(N)}$. The distinguisher thus attains advantage $\ge \frac{3}{8} N^{-B'} 2^{-t} - 2^{-\Omega(N)} \ge N^{-(3 c_A + 4 B' + 1)}$ infinitely often, contradicting Theorem~\ref{thm:poly-lwe}.
\end{proof}

\subsection{Non-Interactive Zero Knowledge}\label{sec:nizk}

\begin{corollary}[NIZK for $\NP$ via~\cite{PS19,CCHLRRW19,FLS99,ACPS09}]\label{cor:nizk}
Fix a rational $0 < \kappa < 1$ and any $\cL \in \NP$ with polynomial-time relation $R_{\cL}$. Under $\HS(\kappa)$, there is a strict-PPT NIZK proof system $(\mathrm{Setup}, P, V)$ for $\cL$ ($V$ deterministic) with a fixed-length, pseudorandom common reference string $\mathrm{crs} \in \{0,1\}^{\poly(N)}$ (independent of $\lvert x \rvert$) and a fixed polynomial $v_{\cL}(\lvert x \rvert, N) \ge 3$ such that:
\begin{enumerate}[nosep,label=(\roman*)]
  \item \emph{Perfect completeness:} For all sufficiently large $N$, every $(x, w) \in R_{\cL}$ with $v_{\cL}(\lvert x \rvert, N) \le 2^N$, and all coins, $V(\mathrm{crs}, x, P(\mathrm{crs}, x, w)) = 1$.
  \item \emph{Adaptive statistical soundness:} For all sufficiently large $N$, $\Pr_{\mathrm{crs} \leftarrow \mathrm{Setup}(1^N)}[\exists x \notin \cL,\, \pi : V(\mathrm{crs}, x, \pi) = 1] \le 2^{-N}$ (against unbounded provers; $V$ rejects if $v_{\cL}(\lvert x \rvert, N) > 2^N$).
  \item \emph{Adaptive multi-theorem zero knowledge:} There is a strict-PPT simulator $(\Sim_0, \Sim_1)$ such that no strict-PPT $\cA(1^N)$, given the reference string and adaptive queries $(x_j, w_j)$ (returning $\bot$ unless $(x_j, w_j) \in R_{\cL}$ and $v_{\cL}(\lvert x_j \rvert, N) \le 2^N$), distinguishes $(\mathrm{crs}, P(\mathrm{crs}, \cdot, \cdot))$ from $(\widetilde{\mathrm{crs}}, \Sim_1(\widetilde{\mathrm{crs}}, \tau, \cdot))$ (for $(\widetilde{\mathrm{crs}}, \tau) \leftarrow \Sim_0(1^N)$, where $\Sim_1$ gets only $x_j$) with non-negligible advantage.
\end{enumerate}
\end{corollary}
\begin{proof}[Proof sketch]
Following~\cite{PS19,CCHLRRW19}, we build a correlation-intractable hash (CIH) for bounded-depth circuits from Corollary~\ref{cor:fhe} (retaining $m_Q, m_{\pk}, \bG, B_{\mathrm{fresh}}, B_{\mathrm{boot}}$) and affine-KDM encryption~\cite{ACPS09}, and apply it to parallel Blum Hamiltonicity~\cite{Blu86} with the FLS OR-trick~\cite{FLS99}.

\emph{Correlation-intractable hash.}
Set $t := m_Q = (N+1) r_Q$ and identify $\{0,1\}^t$ with $\ZZ_Q^N \times \ZZ_Q$, writing $f_z(\xi) = (\ba, b)^\top$ with bits $a_{i,j}, b_j$. For depth bound $L = L(N) \ge 1$ and secret $z \in \{0,1\}^{n_z}$, sample $\bs^{(0)}, \dots, \bs^{(L)} \sim \bar{\chi}^N$ and $(\mathrm{evk}_\ell)_{\ell=0}^{L-1}$ as in Corollary~\ref{cor:fhe}, encrypt each bit of $z$ via secret-key GSW under $\bs^{(0)}$, and for $(i, j) \in [N] \times \{0, \dots, r_Q - 1\}$ draw $\bu_{i,j} \getsr \ZZ_Q^N$, $e'_{i,j} \sim \bar{\chi}$ and form~\cite{ACPS09}
\[
  \bc_{i,j} := \bigl(\bu_{i,j} - 2^j \be_i,\, \bu_{i,j}(\bs^{(L)})^\top + e'_{i,j}\bigr)^\top \bmod Q \in \ZZ_Q^{N+1}
\]
($\be_i$ the $i$-th standard basis vector), so $\bt_{\bs^{(L)}}\bc_{i,j} \equiv 2^j s_i^{(L)} + e'_{i,j} \pmod Q$. Let $k_0$ collect the encryptions of $z$, $(\mathrm{evk}_\ell)$, and $(\bc_{i,j})$. Given a fan-in-$2$ NAND circuit $U(z, \xi) = f_z(\xi)$ of depth $\le L$, run Corollary~\ref{cor:fhe}'s evaluation on each of the $t$ output bits (encoding public bits of $\xi$ as $\xi_\alpha \bG$, stopping before column extraction) to get level-$L$ GSW ciphertexts $\bC_{a,i,j}, \bC_{b,j}$ (noise $\le B_{\mathrm{boot}}$ for large $N$), and output
\[
  H_{k_0}(\xi) := \sum_{j=0}^{r_Q - 1} \bC_{b,j}\bG^{-1}\bigl((\bzero, 2^j)^\top\bigr)
    - \sum_{i=1}^N \sum_{j=0}^{r_Q - 1} \bC_{a,i,j}\bG^{-1}(\bc_{i,j})
    + (\bzero, Q/2)^\top \bmod Q.
\]
Since $\bG^{-1}((\bzero, 2^j)^\top)$ has Hamming weight $1$, we have $\bt_{\bs^{(L)}}(H_{k_0}(\xi) - f_z(\xi)) \equiv Q/2 + e_{\mathrm{tot}} \pmod Q$ with $\lvert e_{\mathrm{tot}} \rvert \le r_Q B_{\mathrm{boot}} + N r_Q (B_Q + m_Q B_{\mathrm{boot}}) = O(N^9 \log^4 N) < Q/2$ for all large $N$; hence $H_{k_0}(\xi) \ne f_z(\xi)$ for \emph{every} $\xi$, every such $U$, and \emph{all} coins. Moreover, for any strict-PPT-samplable $(z, \mathrm{aux})$, $(z, \mathrm{aux}, k_0)$ is indistinguishable from $(z, \mathrm{aux}, U(\{0,1\}^{\lvert k_0 \rvert}))$ by the $(L+1)$-step hybrid of Corollary~\ref{cor:fhe} (at level $L$, $\mathrm{evk}_{L-1}$ and $(\bc_{i,j})$ use disjoint queries to Corollary~\ref{cor:nf-lwe}, as subtracting $2^j \be_i$ is a bijection).

\emph{Proof system.}
Let $\cL_{\LWE} := \{(\bA_G, \bb_G^\top) \in \ZZ_Q^{2N \times N} \times \ZZ_Q^{2N} : \exists \bs \in \ZZ_Q^N,\, \be \in [-B_Q, B_Q]^{2N},\; \bb_G^\top \equiv \bA_G\bs^\top + \be^\top \pmod Q\}$; for uniform $y$, $\Pr[y \in \cL_{\LWE}] \le ((4N^2 + 1)^2/Q)^N \le 2^{-N}$ for all $N \ge 2$. Fix a deterministic polynomial-time Karp reduction mapping $(x, y)$ to a directed graph $X = X(x, y)$ on $v = v_{\cL}(\lvert x \rvert, N) \ge 3$ vertices (padded by splitting vertices into in/out copies joined by a directed edge so $v$ depends only on $\lvert x \rvert, N$) that is Hamiltonian iff $x \in \cL \vee y \in \cL_{\LWE}$, with polynomial-time witness maps $w \mapsto C_0$ and $\tau = (\bs_y, \be_y) \mapsto C_1$. Set $\pk_{\mathrm{com}} := \bigl(\begin{smallmatrix} \bA_c \\ \sk_{\mathrm{com}}\bA_c + \be_c \end{smallmatrix}\bigr) \bmod Q$ ($\bA_c \getsr \ZZ_Q^{N \times m_{\pk}}$, $\sk_{\mathrm{com}} \getsr \ZZ_Q^N$, $\be_c \sim \bar{\chi}^{m_{\pk}}$) and $\Enc_{\mathrm{com}}(\pk_{\mathrm{com}}, \mu; \bv) := \pk_{\mathrm{com}}\bv^\top + (\bzero, \mu Q/2)^\top \bmod Q$ ($\bv \in \{0,1\}^{m_{\pk}}$); since $B_{\mathrm{fresh}} < Q/4$ for large $N$, top-two-bit-XOR decryption with $\sk_{\mathrm{com}}$ is perfectly correct.

In $t$-fold parallel directed Blum Hamiltonicity on $X$, the first message $a = (a_1, \dots, a_t)$ commits bit by bit under $\pk_{\mathrm{com}}$ to a permutation matrix $P_r$ ($P_r[\pi_r(u), u] = 1$, $\pi_r \in S_v$ drawn via Lemma~\ref{lem:hs-samplers}(c) with unary parameter~$N$) and $M_r := P_r X P_r^\top$. Define $e^*(X, a) \in \{0,1\}^t$ by $e^*_r := 0$ if the $\sk_{\mathrm{com}}$-decrypted $(P_r, M_r)$ has $P_r$ a permutation matrix and $M_r = P_r X P_r^\top$, and $e^*_r := 1$ otherwise. Parallel decryption (carry-save and carry-lookahead addition mod $2^{r_Q}$) takes $O(\log N)$ NAND depth; checking row/column weights of $P_r$ and $M_r[i, j] \leftrightarrow \bigvee_{u, u'}(P_r[i, u] \wedge P_r[j, u'] \wedge X[u, u'])$ in parallel, then ANDing all $v^2 + 2v$ checks and negating, takes $8\lceil \log v \rceil + O(1)$ NAND depth and $\poly(v, N)$ size. Thus $L(N) := 16 N$ covers every $3 \le v \le 2^N$ for all large $N$ via a canonical circuit $U_v$, with $\lvert k_0 \rvert$ depending only on $N$.

$\mathrm{Setup}(1^N)$ outputs $\mathrm{crs} := (\pk_{\mathrm{com}}, k_0, y)$ with $k_0$ encrypting $\sk_{\mathrm{com}}$ and $y$ uniform. Prover $P$ forms $a$, computes $e := H_{k_0}(X, a)$ via $U_v$ (aborting if $U_v$ exceeds depth $L(N)$), and outputs $\pi$ consisting of $a$ and, for each $r \in [t]$, either openings of all of $(P_r, M_r)$ ($e_r = 0$) or, for the witness cycle $(u_1, \dots, u_v) = C_0(w)$, the cycle $(\pi_r(u_1), \dots, \pi_r(u_v))$ and openings of its $v$ directed edges in $M_r$ to $1$ ($e_r = 1$). Verifier $V$ checks $v \le 2^N$ (and depth $\le L(N)$), recomputes $e$, and verifies all openings (coins in $\{0,1\}^{m_{\pk}}$) together with the isomorphism condition ($e_r = 0$) or that the revealed tuple is a permutation of $[v]$ whose $v$ cycle edges open to $1$ ($e_r = 1$).

\emph{Analysis.}
Completeness~(i) is immediate. For~(ii), whenever $y \notin \cL_{\LWE}$ and $x \notin \cL$ ($v \le 2^N$), $X$ is non-Hamiltonian, so by perfect correctness of $\Enc_{\mathrm{com}}$ only $e = e^*(X, a)$ can be answered from $a$, which $H_{k_0}(X, a) \ne e^*(X, a)$ forbids simultaneously for all $(X, a)$.

For~(iii), $\Sim_0(1^N)$ draws uniform $\pk_{\mathrm{com}}, k_0$ and $y = (\bA_G, \bA_G\bs_y^\top + \be_y^\top \bmod Q)$ ($\bA_G \getsr \ZZ_Q^{2N \times N}$, $\bs_y \getsr \ZZ_Q^N$, $\be_y \sim \bar{\chi}^{2N}$) with $\tau := (\bs_y, \be_y)$; $\Sim_1$ runs $P$ using $C_1(\tau)$. Move from the real game $H_0$ to the simulated game $H_4$ by: ($H_1$) making $k_0$ uniform (Corollary~\ref{cor:nf-lwe}, using $\sk_{\mathrm{com}}$ and $w_j$); ($H_2$) making $\pk_{\mathrm{com}}$ uniform (Theorem~\ref{thm:poly-lwe}, $m_{\pk}$ queries, up to $\TV = 2^{-\Omega(N^2)}$ from $\bar{\chi}$ vs.\ $\chi$; $H_0 \to H_2$ also shows $\mathrm{crs}$ is pseudorandom); ($H_3$) switching $y$ to an $\LWE$ sample in $\cL_{\LWE}$ (Theorem~\ref{thm:poly-lwe}, $2N$ queries, same $\bar{\chi}$ error, still using $C_0(w_j)$); and ($H_4$) switching each query from $C_0(w_j)$ to $C_1(\tau)$. Since $\Enc_{\mathrm{com}}(\pk_{\mathrm{com}}, 0)$ and $\Enc_{\mathrm{com}}(\pk_{\mathrm{com}}, 1)$ are shifts of each other,~\eqref{eq:lhl} (mean $\le \frac{1}{2} 2^{-N}$) and Markov's inequality imply that both lie within $\TV \le 2^{-N/2}$ of $U(\ZZ_Q^{N+1})$ except with probability $\frac{1}{2} 2^{-N/2}$ over uniform $\pk_{\mathrm{com}}$. For any such $\pk_{\mathrm{com}}$ and fixed $(\pi_1, \dots, \pi_t)$, by Bayes' rule and data processing one may sample all $2 t v_j^2$ ciphertexts of $a$ uniformly and then draw each opened $\bv$ uniformly from its preimage under $\Enc_{\mathrm{com}}(\pk_{\mathrm{com}}, \mu; \cdot)$ (defaulting to $0^{m_{\pk}}$ if empty), at $\TV$ cost $\le 2 t v_j^2 2^{-N/2}$. Averaging over exact uniform $\pi_r \getsr S_{v_j}$ \emph{after} fixing $a$ (hence $e$) makes the proof distribution independent of the witness cycle. Over $T$ adaptive queries with $v_j \le v_{\max}$, $\TV(H_3, H_4) \le \frac{1}{2} 2^{-N/2} + T(4 t v_{\max}^2 2^{-N/2} + 2 t v_{\max} 2^{-N^2}) = 2^{-\Omega(N)}$ whenever $T, v_{\max} = \poly(N)$.
\end{proof}

\begin{remark}[Variants]\label{rem:nizk-variants}
The hybrids above immediately yield two companion modes with \emph{non-adaptive} computational soundness (for every strict-PPT $(\cS, P^*)$ where $\cS(1^N)$ always outputs $x \notin \cL$ and state $\mathrm{st}$ independently of the reference string, $\Pr[V(\mathrm{crs}, x, P^*(\mathrm{crs}, x, \mathrm{st})) = 1]$ is negligible, proved by switching back to $\mathrm{Setup}(1^N)$ and running $V$): using $\widetilde{\mathrm{crs}}$ from $\Sim_0(1^N)$ gives \emph{statistical} adaptive multi-theorem ZK (for unbounded adversaries making $\poly(N)$ queries of $\poly(N)$ length, via $\TV(H_3, H_4)$), and using a truly uniform $\mathrm{crs}$ gives a URS-model NIZK argument with computational adaptive multi-theorem ZK (via $H_2 \to H_4$). Finally, omitting $y$ (reducing $x \in \cL$ directly to a graph on $v = v'_{\cL}(\lvert x \rvert) \ge 3$ vertices, $v \le 2^N$) and setting $e := H_{k_0}(X, a) \oplus \br$ for a uniform shift $\br \in \{0,1\}^t$ included in $\mathrm{crs}$---with $k_0$ encrypting $(\sk_{\mathrm{com}}, \br)$ to block $e^*(X, a) \oplus \br$ in CRS mode---gives \emph{perfect} adaptive soundness (for large $N$) with computational single-theorem non-adaptive ZK (for strict-PPT-sampled $(x, w) \in R_{\cL}$) in CRS mode, and, in the URS model, non-adaptive computational soundness together with \emph{statistical} single-theorem non-adaptive ZK for $\poly(N)$-length statements (draw uniform $(\pk_{\mathrm{com}}, k_0, e)$, run Blum's honest-verifier simulator committing to $0$ on unopened entries when $e_r = 1$, and set $\br := H_{k_0}(X, a) \oplus e$; by~\eqref{eq:lhl}, $\TV \le 2 t v^2 2^{-N} + 2 t v 2^{-N^2} = 2^{-\Omega(N)}$).
\end{remark}


\end{document}